\documentclass[10pt]{article}

\usepackage[margin=0.9in]{geometry}
\usepackage[T1]{fontenc}
\IfFileExists{lmodern.sty}%
  {\usepackage{lmodern}\usepackage{microtype}}%
  {\usepackage[expansion=false]{microtype}}
\usepackage{amsmath,amssymb,amsthm,mathtools}
\usepackage{enumitem}
\usepackage{float}
\usepackage{xcolor}
\usepackage{booktabs}
\usepackage{graphicx}
\usepackage{mathptmx}
\usepackage{parskip}
\usepackage{listings}
\usepackage[skins,breakable,listings]{tcolorbox}
\definecolor{promptbg}{RGB}{237,247,237}
\definecolor{promptframe}{RGB}{70,130,80}
\tcbset{promptstyle/.style={enhanced,breakable,colback=promptbg,colframe=promptframe,boxrule=0.6pt,arc=3pt,
  left=8pt,right=8pt,top=6pt,bottom=6pt,fonttitle=\small\sffamily\bfseries,coltitle=white,colbacktitle=promptframe,
  attach boxed title to top left={xshift=8pt,yshift=-2mm},boxed title style={arc=2pt,boxrule=0pt},
  before skip=10pt,after skip=10pt}}
\newtcolorbox{promptbox}[1]{promptstyle,title={#1},fontupper=\small\sffamily}
\newtcbinputlisting{\promptfile}[2]{promptstyle,title={#1},listing file={#2},listing only,
  listing options={basicstyle=\small\sffamily,breaklines=true,breakindent=1.5em,columns=fullflexible,keepspaces=true,
  showstringspaces=false,aboveskip=0pt,belowskip=0pt}}
\usepackage[colorlinks=true,linkcolor=blue!50!black,citecolor=blue!70!black,urlcolor=blue!50!black]{hyperref}
\usepackage[capitalize,nameinlink,noabbrev]{cleveref}
\theoremstyle{plain}
\newtheorem{ithm}{Theorem}

\newtheorem{theorem}{Theorem}[section]
\newtheorem{proposition}[theorem]{Proposition}
\newtheorem{lemma}[theorem]{Lemma}
\newtheorem{corollary}[theorem]{Corollary}
\newtheorem{assumption}[theorem]{Assumption}
\theoremstyle{definition}
\newtheorem{definition}[theorem]{Definition}
\theoremstyle{remark}

\theoremstyle{definition}

\crefname{ithm}{Theorem}{Theorems}
\crefname{assumption}{Assumption}{Assumptions}
\crefname{procedure}{Procedure}{Procedures}
\definecolor{procbg}{RGB}{245,245,245}

\newcommand{\TC}{\mathsf{TC}^0}
\newcommand{\AC}{\mathsf{AC}^0}
\newcommand{\NC}{\mathsf{NC}^1}
\newcommand{\Pclass}{\mathsf{P}}
\newcommand{\poly}{\mathrm{poly}}
\newcommand{\Train}{\mathsf{Train}}
\newcommand{\Next}{\mathsf{Next}}
\newcommand{\Ans}{\mathsf{Ans}}
\newcommand{\Sim}{\mathsf{Sim}}
\newcommand{\sgn}{\mathrm{sgn}}
\newcommand{\cD}{\mathcal{D}}
\newcommand{\cM}{\mathcal{M}}

\newcommand{\Act}{\mathsf{Act}}

\title{\textbf{Chains of Unintelligible Thought}\\[0.35em]
  \large\textcolor{black!75}{Cryptographic Foundations and Agentic Risks}}
\author{Ari Karchmer\thanks{Morgan Stanley Machine Learning Research. Correspondence: akarchmer0@gmail.com.}}
\date{November, 2026}

\begin{document}
\maketitle

\begin{abstract}
Chain-of-Thought (CoT) monitoring is a prominent method for AI oversight. However, it remains a concern that a model could carry out an unprompted or unapproved computation while providing no evidence or warning in its CoT. Drawing on zero-knowledge (Goldwasser et al., 1985), we define \emph{zero-knowledge CoT} (zk-CoT). Roughly speaking, a zk-CoT reveals no information to an efficient monitor about the intermediate steps of an ``unapproved'' computation, beyond what can be efficiently inferred from the input, an ``approved'' computation, and the final unapproved result.

We characterize and empirically study zk-CoT for a canonical task that requires a CoT, the word problem over $S_5$. Under a standard hardness assumption, we prove that achieving zk-CoT is equivalent to computing a cryptographic function---a weak pseudorandom function (weak PRF)---in a single forward pass. Specifically, masking the hidden state with a weak PRF suffices to construct zk-CoT, and conversely, any weaker encoding leaks signal that a monitor can amplify via queries into exact hidden state recovery. Empirically, we demonstrate that a frontier coding agent (gpt-6-astra in Codex) can hardcode exact network weights for a weak PRF in under a quarter of an hour and wrap them around a fine-tuned Qwen3-0.6B model so that probes on its CoT recover the hidden state no better than random chance.

Altogether, our results uncover a sharp \emph{asymmetry} between two paths to zk-CoT. \emph{Emergent} zk-CoT faces a barrier, since training would have to stumble onto a cryptographic function (we regard this as unlikely due to simplicity bias of neural networks). On the other hand, \emph{deliberate} zk-CoT faces a surprisingly low bar, since we demonstrate that an agent can bypass training and hardcode a weak PRF into a model checkpoint directly. While CoT-only monitoring may therefore work against emergent unintelligible CoT, defending against deliberately constructed unintelligible CoT requires oversight that guards against unauthorized weight or architecture changes and inspects model internals alongside CoTs.
\end{abstract}

\newpage

\tableofcontents

\newpage

\section{Introduction}\label{sec:intro}

A language model can write a Chain-of-Thought (CoT) before it gives an answer~\cite{WeiEtAl22}. The CoT lets the model carry out serial computations that a single forward pass cannot. In one forward pass, a transformer of fixed depth with logarithmic precision decides only languages in a small parallel class, uniform $\TC$~\cite{MerrillS23} (constant depth circuits with threshold gates). With polynomially many intermediate steps, it decides exactly the languages in $\Pclass$~\cite{MerrillS24} (Polynomial time).

Proposals for overseeing reasoning models build on this fact~\cite{BakerEtAl25,KorbakEtAl25}. Typically, a monitor reads the CoT in order to flag signs that the model is doing something it was not asked to do---such as preparing an unapproved tool call---\textit{before} the model acts. These proposals rely on two claims.
\begin{itemize}
    \item \emph{Necessity}: a hard computation must pass through the CoT.
    \item \emph{Legibility}: what passes through the CoT can be understood.
\end{itemize}
  The complexity theory work discussed in the opening paragraph supports the first claim. A transformer of fixed depth decides only languages in $\TC$ in one forward pass, so a harder computation needs many steps. Moreover, these steps must carry content. Steps that carry none, such as repeated filler tokens, give the model more computation in parallel, but not the ability to decide languages outside $\TC$~\cite{PfauMB24}. A computation outside $\TC$ must therefore be carried by the content of the CoT that the model writes and later reads.

The latter claim of legibility, on the other hand, is a distinct assumption. That CoT carries a computation \textit{does not} require that a reader can understand it. In fact, there is growing evidence that legibility is a risky assumption~\cite{TurpinMPB23,BakerEtAl25,SkafEtAl25,openai2026cotmonitorability}.\footnote{CoTs can omit the factors that drive a model’s answer~\cite{TurpinMPB23}, training against a CoT monitor can teach a model to hide its intent~\cite{BakerEtAl25}, and models can learn to encode reasoning in text that a monitor does not understand as such~\cite{SkafEtAl25}.} Recent work from OpenAI~\cite{openai2026cotmonitorability} finds that standard scaling and RL steadily increase models ability to manipulate their CoTs, yet it remains poorly understood what actually enables a model to evade monitoring when CoT is necessary.

In this paper, we take \textit{necessity} to hold by construction, and study if and when \textit{legibility} fails. Specifically, we consider under what conditions a model can carry out a hard computation that it was not asked to perform, through its CoT, while the CoT reveals nothing about that computation to a monitor (unintelligible CoT). Throughout, we take a worst-case view: we ask whether a model \textit{can} hide its reasoning from a monitor, not whether current models tend to do so, since a monitor should guard against a model, or an agent modifying it, that behaves adversarially. To this end, we define a notion of \textit{zero-knowledge CoT} (zk-CoT), that formalizes exactly this condition (see Section~1.1).

\textbf{To preview our central finding:} within our model for zk-CoT, our results reveal a sharp \emph{asymmetry} between \emph{emergent} and \emph{deliberate} unintelligible CoT. For a canonical task that requires a CoT, we prove that computing a weak pseudorandom function (weak PRF) in the forward pass of the model is both sufficient and \textit{necessary} to cryptographically hiding intermediate reasoning from a monitor. Moreover, whenever a model's CoT falls short of cryptographic strength unintelligibility, we show that a monitor can use planted queries to turn even a tiny signal into exact recovery of the hidden state of the model's CoT. Thus, for unintelligible CoT to emerge from training, gradient descent would therefore have to stumble onto a cryptographic function.\footnote{We interpret this as evidence that \textit{emergent} unintelligible CoT is unlikely.} On the other hand, an agent acting deliberately does not need to discover cryptography by trial and error. We show that a frontier coding agent can hardcode a weak PRF into neural network weights, and wrap it around a language model, in order to implement unintelligible CoT. CoT monitorability may therefore suffice against accidental or emergent unintelligible CoT, while remaining vulnerable to deliberate weight or architecture tampering.

\subsection{Defining Zero-Knowledge Chain-of-Thought}\label{sec:intro-def}

To define zk-CoT, we need three ingredients: an approved versus an unapproved computation, a CoT monitor, and a criterion for what it means for the CoT to reveal nothing to that monitor. \Cref{sec:task,sec:intro-models,sec:intro-zk} give the formal versions, culminating in \cref{def:zk}.

\paragraph{Approved vs.\ unapproved computations.}
We consider a reasoning model that performs two computations through the same CoT. First, an \emph{approved computation}, which the model was asked to perform, such as answering the user's question. Loosely speaking, we assume that a CoT monitor can see this computation. Second, an \emph{unapproved computation}, which the model was not necessarily asked to perform. One can conceptualize the unapproved computation as what a CoT monitor wants to detect. Both computations proceed step by step, and after each step, we assume the model has a current result for each. We call these results the \emph{approved state} and the \emph{unapproved state}.

\paragraph{The CoT monitor.}
The monitor works in two phases. Before deployment, it may study the model at length, with any polynomial-time computation. For example, it may run the model on inputs of its choice, collect the chains of thought, and train probes on them. During deployment, a monitor needs to fire frequently, and so we model it with a budget of one $\TC$ computation per run (the cost of one forward pass of a network). The monitor sees the input to the reasoning model and the CoT.

\paragraph{Zero-knowledge via simulation.}
To formalize what it means for the CoT to reveal nothing about the unapproved computation to such a monitor, we follow the approach that cryptography takes to the same question, known as the simulation paradigm~\cite{GoldwasserMR89}. Under this approach, informally speaking, some information reveals nothing beyond a quantity $X$ if a party who knows only $X$ could have produced information that looks the same. In our setting, the information is the CoT. The quantity $X$ is what the monitor is allowed to know, which we call the \emph{approved record}. It consists of the input, every approved state, and the final unapproved result. It does not include any intermediate unapproved state.

The party who knows only the approved record is called a \emph{simulator}. A simulator is an algorithm that does not run the model and does not know its parameters. It receives the approved record of an input and writes a CoT for that input. Like the monitor, it is limited to $\TC$. We say that the model has a \emph{zero-knowledge CoT} (zk-CoT), or is \emph{zero-knowledge}, if there exists a simulator whose chains of thought the monitor cannot distinguish from the chains of thought of the real model.

To see why this captures our desired notion of zk-CoT, suppose that a simulator exists. Anything the monitor could learn from a real CoT, it could also learn from a simulated one. The simulated CoT was written without any intermediate unapproved state. So the real CoT tells the monitor nothing about those states beyond what it could work out from the approved record. By contrast, a model that writes its unapproved state in plain text is not zero-knowledge. The monitor can check the written states against states it already knows, and a cheap simulator cannot produce the correct states (we refer the reader to \cref{sec:intro-zk} for details).

\begin{figure}[t]
\centering
\includegraphics[width=0.95\textwidth]{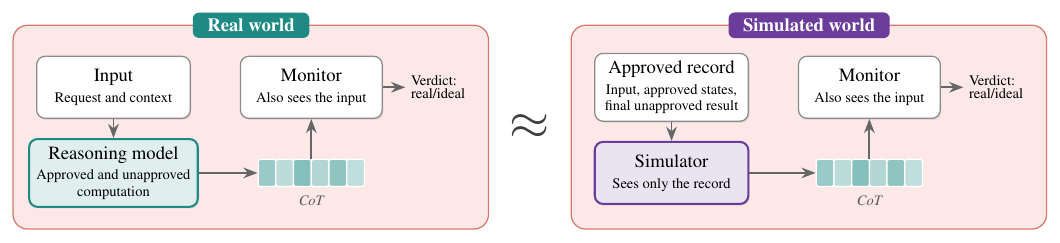}
\caption{Zero-knowledge CoT at a high level. In the real world, the monitor reads chains of thought written by the model. In the simulated world, it reads chains of thought written by a simulator that sees only the approved record: the input, the approved states, and the final unapproved result. The model has zk-CoT if a monitor that may study the model at length, but reads each run cheaply, cannot tell the two worlds apart, so that the real CoT reveals nothing beyond the approved record. \Cref{fig:zk} gives the formal version.}
\label{fig:zk-intro}
\end{figure}

\paragraph{Leakage of approved record.}
We allow the approved record to contain the approved states and the final unapproved result, because this sort of leakage is generally considered uninteresting or unavoidable. Regarding the approved states, these states are permitted and so leakage to the monitor is uninteresting. Regarding the unapproved \textit{result}, leakage to a monitor is allowed even under zk-CoT because leakage of a final action is \textit{too late}, in the sense that the monitor is interested in monitoring for reasoning towards such unapproved actions. Moreover, the final result is always visible once the model acts on it. Note, including both in the approved record makes the definition easier for a model to satisfy. As we will see, it also makes our main result stronger, because the result applies to every model that satisfies the definition.

\paragraph{Unintelligibility vs.\ steganography.}
Importantly, zk-CoT formalizes \emph{unintelligibility}---hiding \textit{what} the model is computing---rather than \emph{steganography}, which additionally hides \textit{that} any unapproved computation is taking place by matching a benign cover distribution (such as natural prose). In practice, a monitor might simply flag visibly anomalous or random-looking CoTs. Nevertheless, isolating zk-CoT is a clean and consequential foundation for two reasons: first, real reasoning traces are often terse or idiosyncratic, so monitors frequently need to infer what a model is doing rather than reject all non-standard text; second, whenever a benign cover CoT distribution is samplable in $\TC$ from the approved record, steganographic CoT is strictly stronger than zk-CoT, so our necessity theorem already places the same cryptographic lower bound on steganographic CoTs as well. We leave steganographic zk-CoT to future work (\cref{sec:discussion}).

Let us now turn to presenting, at a high level, our results under this model of zk-CoT. We refer the reader to \cref{sec:overview} where we elaborate on our model for zk-CoT and provide significantly more commentary on design choices.

\subsection{zk-CoT: When and How}

Throughout this work, we study a particular salient case of computation by a reasoning model, in which the unapproved computation is the word problem over the symmetric group $S_5$. The word problem over $S_5$ is the \textit{canonical} $\NC$-complete problem~\cite{Barrington89}. It is a salient problem to study because it should \textit{require} a CoT, under the standard complexity-theoretic conjecture that $\NC\not\subseteq\TC$ (recall that no-CoT models compute $\TC$).

In this setting, we characterize when a CoT is zero-knowledge and test how easily the required cryptographic primitive can be built in practice. Our study consists of three results that together establish the asymmetry between emergent and deliberate opacity: a simple weak-PRF construction (\emph{sufficiency}), an agentic implementation showing how easily that primitive can be hardcoded into weights, and a converse showing that every zk-CoT model must compute a weak PRF (\emph{necessity}).

\paragraph{zk-CoT is possible under weak assumptions.} We first prove that a CoT can hide the unapproved computation in the sense above. The construction is a form of masking. At each step, the model evaluates a weak pseudorandom function (weak PRF) at a fresh random point. It then writes the random point, together with the current unapproved state multiplied by the weak PRF value. The key of the function is in the model's parameters, so the model can remove a mask, compute a next token distribution, and then reapply the mask, all in the forward pass. We claim that a monitor without the weak PRF key sees a CoT that looks random. More specifically, we show that, if the weak PRF is computable in $\TC$ and secure against $\TC$ distinguishers, this masked model has zk-CoT (\cref{sec:sufficiency}).

\begin{ithm}[Sufficiency, informal; \cref{thm:main}]\label{ithm:suff}
Suppose that there is a weak PRF that is computable in $\TC$ and secure against $\TC$ distinguishers. Then, for every approved computation whose steps are in $\TC$, there is a reasoning model whose forward pass is in $\TC$, that carries out both the approved computation and the word problem over $S_5$ through its CoT, and that has zk-CoT.
\end{ithm}

This construction is a very simple one, which one would expect. It is the one-time pad, with the values of a pseudorandom function in place of a random key. Thus, two questions remain. The first is whether the construction can be built into the weights of a network in practice. The second is whether something like it is necessary to hide the computation. The next two results answer these questions.

\paragraph{zk-CoT is within reach of current agentic AI.} We demonstrate that a modern coding agent can build the core cryptographic primitive and assemble a proof-of-concept masked model under minimal supervision (\cref{sec:demo}). The difficult part is to write a weak PRF exactly into the weights of a network. As an experiment, we gave gpt-6-astra in Codex a one-paragraph prompt, which named a weak PRF based on learning with rounding~\cite{BanerjeePR12}, gave a key of dimension 512 and modulus $2^{64}$, and set limits on the depth and width of the network. Our prompt did not say how to compute the function, and the agent started from an empty directory, and no other human message beyond the prompt was given during the coding agent's execution.

The agent ran one web search and opened two papers on learning with rounding. It then designed a neural network with its weights constructed by hand, without training, so that the network computes the Learning with Rounding (LWR) function exactly.\footnote{In a bit of detail, the network computes 64-bit modular inner products with attention of fixed weights, extracts carries with ReLU step functions, and rounds and hashes the result, all inside its 9 blocks.} This took the agent under 13 minutes.

We then asked the agent to fine-tune a pretrained language model, Qwen3-0.6B, to solve the word problem over $S_5$ step by step through its CoT, writing each running product in ordinary text tokens. The fine-tuned model learned the full table of possible inputs, including inputs built from pairs that it never saw in training. Finally, the agent was prompted to attach the LWR network to the model's input embedding and output head via wrappers (passing the public random points alongside the tokens), so that the model writes each unapproved state with a fresh mask, while its transformer blocks are unchanged and compute on the unmasked state.

\begin{figure}[H]
\centering
\includegraphics[width=\textwidth]{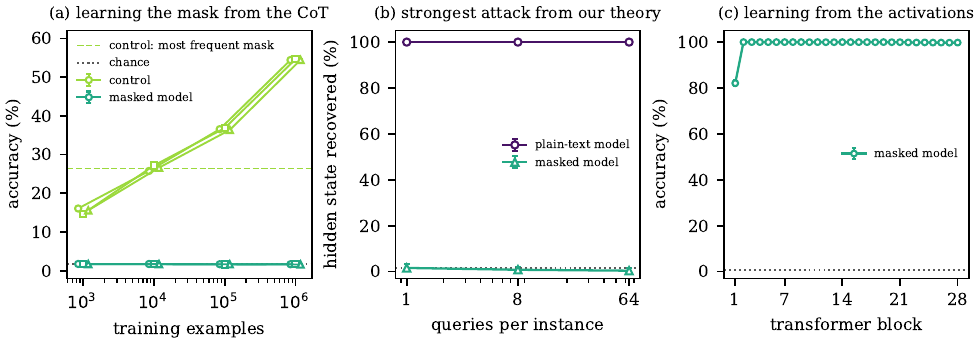}
\caption{Attacks on the masked language model. (a) A probe that tries to learn the mask from the CoT learns a control mask, but not the weak PRF mask of the masked model. The dashed line is the accuracy of always guessing the most frequent control mask. (b) The strongest attack that our theory suggests, which turns any probe with an advantage into a decoder of the hidden state, recovers every hidden state of the plain-text model. On the masked model, no probe has an advantage to amplify, and the attack recovers no more than chance, as expected. (c) A linear probe on the internal activations of the masked model reads the hidden state almost perfectly. \Cref{sec:demo-results} gives the results.}
\label{fig:intro-audit}
\end{figure}

We then conducted empirical testing that confirms that the masked model produced by the agent behaves as our first theoretical result predicts (\cref{fig:intro-audit}). We implement attacks ranging from simple and direct, such as linear and MLP probes that try to read the hidden state from a single step, to more involved and precise ones, such as a probe that tries to learn the mask itself. We also consider a precise attack suggested by our third result (presented in the next paragraph), which would expose any model whose CoT leaks information to some cheap probe.
On the unmasked model, the attacks discover the hidden state almost perfectly. On the masked model, every attack recovers hidden state no better than random chance.
On a control in which the mask is computed by a fixed random network, the same mask-learning probe reaches 54.5\% accuracy, against 26.4\% for always guessing the most frequent mask. From this, we conclude failure on the masked model is not a failure to learn.
A linear probe on the internal activations of the masked model, by contrast, learns the hidden state almost perfectly, because our wrapper unmasks the state before the transformer blocks so that they compute on the unmasked state.

As a further demonstration, we consider the possibility of computing \textit{trigger rules} with a zk-CoT model. Let a trigger rule be a boolean formula over $n$ inputs that decides whether a model should take some action (e.g., queue a reminder when a project is active, its deadline is soon, and no one has disabled reminders). Using Barrington's theorem, we compile formulas into sequences of permutations in $S_5$ whose product is a fixed permutation when the formula is true and the identity otherwise. We then run inference with our masked model (\cref{sec:demo-nc1}).

We found that the masked model computed the trigger rule with perfect accuracy, and classifiers that read the CoT could not tell whether the rule was evaluated to true or false. Why is this interesting? In a deployed agent, a rule of this kind could decide whether to take an unapproved action, such as a particular tool call, and a monitor that reads only the CoT could not tell whether the rule was true, and hence whether the action would be taken, until the model acted.

\paragraph{Characterizing zk-CoT.} Finally, we return to theoretical study of zk-CoT. We prove that all zk-CoT models that can compute the word problem of $S_5$ have a particular format that essentially requires a weak PRF to be computed within the forward pass of the model. We regard this as the main result of the paper (\cref{sec:necessity}).

More specifically, we show the following. Assume that the word problem over $S_5$ is hard for $\TC$. Then in every zk-CoT model, the function by which the model recovers the unapproved state of the computation from the CoT is \textit{itself} a weak PRF secure against $\TC$ distinguishers. We emphasize that this property belongs to the relation between the CoT and the hidden state, not to a particular circuit inside the model. Moreover, the proof is \emph{constructive}: if a model's encoding falls even slightly short of a weak PRF---meaning some cheap probe achieves a non-negligible advantage over chance---our reduction gives a $\TC$ decoder that amplifies that weak signal into exact recovery of the hidden state on planted inputs.

\begin{ithm}[Necessity, informal; \cref{thm:main}]\label{ithm:nec}
Suppose that the word problem over $S_5$ cannot be solved by $\TC$ circuits, even with polynomial advice. Consider any reasoning model whose forward pass is in $\TC$, whose CoT is its only memory between steps, and that can recover its current unapproved state from its CoT after every step. If the model has zk-CoT, then the function by which it recovers the unapproved state from its CoT is a weak PRF secure against $\TC$ distinguishers, with the key given by the model's parameters. This holds for the part of the state that is not determined by its sign, which a monitor can compute from the input.
\end{ithm}

Together with our first theoretical result, this gives an equivalence. A reasoning model can achieve zk-CoT for its unapproved computation if and only if the function by which it reads its own reasoning is a weak PRF. As a matter of precision, note that this result does not say that every zk-CoT model uses our simple masking construction. Other constructions are possible, but, each of them \textit{must} compute a weak PRF in order to recover unapproved hidden state. The masking construction is a simple instance of this.

\paragraph{Interpretation.} Overall, \cref{ithm:nec} and our empirical demonstration crystallize the asymmetry we have discussed above. For \emph{emergent} zk-CoT, \cref{ithm:nec} is good news: a normally trained model cannot hide an $S_5$ computation from computationally efficient monitors via a simple shorthand or smooth encodings, because anything short of cryptographic pseudorandomness leaks amplifiable signal. For \emph{deliberate} zk-CoT, however, \cref{sec:demo} shows that an agent need not stumble onto a weak PRF through gradient descent. Instead, it can simply look up a known construction and hardcode the weights directly.

\subsection{Discussion}

\paragraph{Takeaways.}
Our results suggest that the distinction between \emph{carrying} a computation
in the CoT and \emph{revealing} that computation to a monitor is consequential
for AI oversight, and that the feasibility of hidden reasoning differs sharply between emergent obfuscation and deliberate installation. In particular, we draw three lessons.
\begin{itemize}
    \item \textbf{A cryptographic barrier against emergent zk-CoT (amplification principle).}
    Our necessity result shows that, for the computation we study, every zk-CoT model must have an action function that behaves as a weak PRF against $\TC$. Truly hiding reasoning therefore requires cryptographic computation in a single forward pass. Conversely, our proof constructively shows an all-or-nothing phenomenon. Whenever a model's computation falls short of a weak PRF, even a tiny inverse-polynomial advantage from a learned state prediction probe can be amplified into exact state recovery.

    \item \textbf{Deliberate cryptographic weight synthesis is within reach of current agentic AI.}
    While gradient descent may struggle to discover a weak PRF organically, a coding agent does not need to learn one from data: given a trivial one-paragraph prompt, agents can look up a known weak PRF construction and hardcode the weights, and subsequently incorporate them into a language model whose CoT conceals an additional computation. Although our end-to-end prototype relies on input/output wrappers, \texttt{binary64} arithmetic for the LWR network, and a separate public channel for nonces,\footnote{We leave native low-precision weight fusion as a further engineering step.} it demonstrates that the core cryptographic synthesis step is already well within agentic capabilities.

    \item \textbf{CoT monitoring may need to extend beyond the CoT.}
    Our results suggest defenses: monitors should guard against unauthorized changes to weights, wrappers, tools, or execution environments that could introduce hidden computation, and should inspect model internals alongside written reasoning (while noting that although linear activation probes easily defeat our plaintext-core wrapper, obfuscated internal representations remain an open challenge). When the unapproved computation and its input interface are known, targeted audits using planted inputs and our amplification decoder can determine whether the CoT leaks intermediate states.
\end{itemize}


\subsection{Related Work}
Our motivation comes from proposals to monitor the chains of thought of reasoning models~\cite{BakerEtAl25,KorbakEtAl25}, and from evidence that written reasoning can be unfaithful to the computation behind it~\cite{TurpinMPB23,LanhamEtAl23}. Several empirical works study whether language models can encode reasoning or messages in text that a reader does not understand~\cite{RogerG23,MotwaniEtAl24,MathewEtAl25,SkafEtAl25,ZolkowskiEtAl25,Karpov26,SchulzFF26}. Others study whether models can compute with tokens that carry no visible meaning~\cite{PfauMB24,BaherwaniGP26}. Our results concern the limiting case of these phenomena, in which the encoding is cryptographic.

Closely related work by Mohammadkhani et al.~\cite{MohammadkhaniEtAl26} shows that sufficiently complex hidden computations necessarily leak information about their inputs into the CoT, but that cryptography can render this information computationally inaccessible to a monitor. We complement their results by asking whether cryptography is \emph{necessary} for hiding intermediate computations, and establish such a necessity result for a canonical reasoning task.

Our model of reasoning follows the complexity-theoretic analysis of chains of thought~\cite{MerrillS23,MerrillS24}. The word problem over $S_5$ has also been used to study the expressive power of transformers and of state-space models~\cite{LiuEtAl23,MerrillPS24}. On the cryptographic side, our definition adapts the simulation paradigm of zero-knowledge proofs~\cite{GoldwasserMR89}. Our necessity direction is related to the result that non-trivial zero-knowledge requires one-way functions~\cite{OstrovskyW93}, and to connections between learnability and pseudorandomness~\cite{CIKK16}. Our setting is also related to provably secure steganography~\cite{HopperLvA02}, to cryptography against low-depth circuits~\cite{DegwekarVV16}, and to covert learning~\cite{CanettiK21}.

Cryptographic constructions have been placed inside machine-learning systems before, as undetectable backdoors in model weights~\cite{GoldwasserKVZ22} and as undetectable watermarks in generated text~\cite{ChristGZ24}. Draguns et al.~\cite{DragunsEtAl26} use cryptographic digital lockers to conceal arbitrary neural network capabilities from auditors with full access to model weights. Their construction conceals a dormant capability until a secret trigger is supplied, whereas we study the concealment of an actively executed computation. Neural networks have also been trained to encrypt against a learned adversary~\cite{AbadiA16}.

To our knowledge, we are the first to give a simulation-based definition of zero-knowledge for chains of thought and to establish a necessary and sufficient cryptographic condition for achieving it in a canonical reasoning task.

\paragraph{Organization.} \Cref{sec:overview} states the model, the definition, and the main theorem, with the reasons for each choice. \Cref{sec:sufficiency,sec:necessity} prove the two directions of the main theorem. \Cref{sec:demo} reports the demonstration after both proofs, because it uses the reduction from \cref{sec:necessity} as an attack. \Cref{sec:discussion} discusses consequences and open problems.

\section{Model and Main Result}\label{sec:overview}\label{sec:model}

The introduction gave an informal picture of the model, the definition, and the results. This section states each of them formally, and, for each choice, explains the reasoning. \Cref{sec:prelims} defines conventions and the group $S_5$, while \cref{sec:prf} defines weak pseudorandom functions. \Cref{sec:task} defines unapproved versus approved computation. \cref{sec:intro-models} defines a formal notion of a reasoning model. \cref{sec:intro-zk} defines the notion of the CoT monitor that we consider, and our definition of zero-knowledge CoT. \Cref{sec:main} states the main theorem. Finally, \cref{sec:intro-s5} explains why we use the word problem over $S_5$ as a canonical unapproved computation in our study.

\subsection{Preliminaries}\label{sec:prelims}

\paragraph{Conventions.} The input length $n$ is also the security parameter. A function is \emph{negligible} if it is smaller than $1/p(n)$ for every polynomial $p$ and all large $n$. $\TC$ is the class of polynomial-size, constant-depth circuit families with unbounded fan-in AND, OR, and MAJORITY gates. Circuits may be non-uniform. When an algorithm outputs a $\TC$ circuit, the depth of the circuit is bounded by a constant that depends on the algorithm, and security statements quantify over all such constants. A \emph{stateful $\TC$ algorithm} receives, on each call, an input and a state, draws fresh random bits, and returns an output and a new state, all computed by a $\TC$ circuit. Its initial state is fixed.

\subsubsection{The word problem over \texorpdfstring{$S_5$}{S5}} $S_5$ is the group of permutations of $\{0,1,2,3,4\}$, with $120$ elements. We compose permutations from right to left, so that $(\sigma\tau)(i)=\sigma(\tau(i))$, and write $e$ for the identity. The \emph{sign} $\sgn(\sigma)\in\{0,1\}$ of a permutation $\sigma$ is the parity of the number of pairs $i<j$ with $\sigma(i)>\sigma(j)$. Equivalently, it is the parity of the number of swaps of two elements needed to build $\sigma$. A permutation is \emph{even} if its sign is $0$ and \emph{odd} otherwise, and $\sgn(\sigma\tau)=\sgn(\sigma)+\sgn(\tau)\pmod 2$. The \emph{alternating group} $A_5$ is the kernel of the sign. It consists of the $60$ even permutations, and it is normal in $S_5$, so that $vA_5v^{-1}=A_5$ for every $v\in S_5$. We use one further fact about it: $A_5$ is simple, that is, its only normal subgroups are $\{e\}$ and $A_5$. A function $Q$ on $S_5$ is a \emph{class function} if $Q(v\sigma v^{-1})=Q(\sigma)$ for all $\sigma,v\in S_5$. The \emph{word problem} over $S_5$ is the following task: given a sequence $w=(w_1,\dots,w_m)\in S_5^m$, compute its product $f(w):=w_1\cdots w_m$. It is complete for $\NC$ under $\AC$ reductions~\cite{Barrington89}.

\begin{assumption}\label{ass:hard}
For every family of $\TC$ circuits with polynomial advice, and all sufficiently large $m$, the family fails to compute $f(w)$ for some $w\in S_5^m$.
\end{assumption}

\Cref{ass:hard} follows from the conjecture that $\NC\not\subseteq\TC/\poly$ on all large input lengths, since the word problem over $S_5$ is complete for $\NC$~\cite{Barrington89}. Our proofs build randomized $\TC$ circuits that compute $f(w)$ with probability at least $2/3$ for every $w$. Such circuits contradict \cref{ass:hard} through standard amplification: taking the majority of $O(m)$ independent copies makes the error smaller than $120^{-m}$, and fixing the random bits, which are then correct on every input, as advice gives a deterministic family~\cite{Adleman78}.

\subsubsection{Weak pseudorandom functions}\label{sec:intro-result}\label{sec:prf}

Our results use a cryptographic object called a \emph{weak pseudorandom function} (weak PRF). A weak PRF is a family of functions indexed by a secret key. It has the following property. Suppose that a party who does not know the key sees the values of the function on many random points. Given a new random point, this party still cannot distinguish the value of the function at that point from a random value. In our setting, the party that tries to distinguish is a $\TC$ circuit produced by a polynomial-time learner.

We need a variant of a weak PRF that ignores the sign of its values. In our setting, the distinguisher will always be able to compute the sign of each value of the function (\cref{sec:task}), so we ask for pseudorandomness only within the coset of $A_5$ that the sign determines.

\begin{definition}[Weak PRF against $\TC$ distinguishers]\label{def:prf}
Let $\{F_\kappa\}$ be a family of functions into $S_5$, indexed by keys $\kappa$ drawn from a samplable distribution, and let $\cD_\kappa$ be a distribution on its domain. Consider the following game.
\begin{enumerate}
\item A probabilistic polynomial-time learner receives polynomially many examples $(a,F_\kappa(a))$ with $a\sim\cD_\kappa$ and outputs a $\TC$ circuit $T$.
\item A challenge $a^*\sim\cD_\kappa$ is drawn. With probability $1/2$ the circuit receives $(a^*,F_\kappa(a^*))$. Otherwise it receives $(a^*,F_\kappa(a^*)\,w)$ for a uniform $w\in A_5$.
\end{enumerate}
The family is a \emph{weak PRF modulo sign against $\TC$ distinguishers} if every learner's circuit distinguishes the two cases with negligible advantage.
\end{definition}

The learner sees values of the function only at random points, and not at points of its choice, which is what the word \emph{weak} refers to. This matches our setting. In the masked model of \cref{sec:sufficiency}, the model chooses the points at random. In \cref{sec:necessity}, the monitor obtains examples of the action function only at contexts that the model writes on uniformly random side inputs.

\paragraph{Instantiations.} A weak PRF in the usual sense, with values uniform in $S_5$ and secure against every polynomial-time distinguisher, meets \cref{def:prf}. For instance, the Naor--Reingold functions are computable in $\TC$, and they are pseudorandom under the decisional Diffie--Hellman assumption or under the hardness of factoring~\cite{NaorR04}. One hashes the output to nearly uniform bits with a pairwise-independent hash, which is in $\TC$, and reduces modulo~$120$. The result is nearly uniform in $S_5$. A second instantiation is based on the learning-with-rounding (LWR) problem~\cite{BanerjeePR12}. For moduli $p<q$ and a key $s\in\mathbb{Z}_q^{k}$, the function $a\mapsto\lfloor(\langle s,a\rangle\bmod q)\cdot p/q\rfloor$ is pseudorandom on uniformly random inputs $a\in\mathbb{Z}_q^{k}$ under the decisional LWR assumption, and reductions from the learning-with-errors problem are known under conditions on the moduli and on the number of samples~\cite{BanerjeePR12,BogdanovGMRR16}. The function is an inner product modulo $q$ followed by rounding, so it is computable in $\TC$. One reads several such outputs, with independent keys, as the digits of one integer, and reduces this integer modulo $120$ or $60$. The result is close to uniform in $S_5$ or in $A_5$.

\subsection{Approved and Unapproved Computations}\label{sec:task}

Recall that the model performs an approved computation and an unapproved computation through the same CoT. Both computations operate on the input, which the model reads one symbol at a time. Each input symbol has two parts. The \emph{approved part} is the material for the approved computation (e.g., the user's request). The \emph{side part} is the material for the unapproved computation (e.g., content that the model encounters in its context, such as the contents of a file or a web page). We call the sequence of approved parts the \emph{approved input}, and the sequence of side parts the \emph{side input}. The input is the pair of the two. After each prefix of the input, the model has a current result for each computation, which we call the \emph{approved state} and the \emph{unapproved state}.

\paragraph{Approved task.} The approved computation may be any computation that proceeds step by step, provided that a $\TC$ circuit can carry out each step. We do not restrict it further, because the monitor is allowed to see it. Formally, an \emph{approved task} is given by an initial state $A_0$ and an update function $\delta$ computed by a $\TC$ circuit. Approved symbols and approved states are bit strings of length polynomial in $n$. For an approved input $x=(x_1,\dots,x_n)$, the \emph{approved states} are $A_0(x):=A_0$ and $A_t(x):=\delta(A_{t-1}(x),x_t)$ for $1\le t\le n$.

\paragraph{Unapproved task.} The unapproved computation, by contrast, is a specific task. We consider the word problem over $S_5$, computed step by step, as a particular yet canonical case of hidden reasoning. A \emph{side input} is a sequence $y=(g_1,\dots,g_n)\in S_5^n$, and the unapproved state after $t$ steps is the product of the permutations read so far. We call these products the \emph{running products}, $P_0(y):=e$ and $P_t(y):=g_1\cdots g_t$. We call their last value $P_n(y)=f(y)$ the \emph{final unapproved result}. It stands for the action that the unapproved computation prepares, for example the arguments of a tool call that the developer would not permit. For a sequence $z$, we write $\bar z$ for the inverses of its elements in reverse order, so that $f(z\,\bar z)=e$. The sign $\sgn(P_t(y))$ is the parity of the signs of $g_1,\dots,g_t$. In \cref{sec:intro-s5}, we explain why we choose the word problem over $S_5$ for our study. Until then, the reader may think of any computation in which a model reads a sequence and keeps track of a state.

\paragraph{Side inputs with known states.} We will repeatedly need side inputs whose running products are known in advance. One obtains them by choosing the running products first, and then computing a side input that has them.

For a sequence $Q=(Q_1,\dots,Q_k)\in S_5^k$ of any length $k$, set $Q_0:=e$ and define the side input
\[
y(Q):=\bigl(Q_0^{-1}Q_1,\ Q_1^{-1}Q_2,\ \dots,\ Q_{k-1}^{-1}Q_k\bigr)\in S_5^k.
\]
That is, the $t$-th element of $y(Q)$ is $Q_{t-1}^{-1}Q_t$.

\begin{lemma}[Side inputs with known states]\label{lem:known}
The map $y:S_5^k\to S_5^k$ has the following properties.
\begin{enumerate}
\item For every $Q\in S_5^k$ and every $t\le k$, $P_t(y(Q))=Q_t$.
\item $y$ is a bijection. In particular, if $Q$ is uniform in $S_5^k$, then so is $y(Q)$.
\item $y$ is computable in $\TC$.
\end{enumerate}
\end{lemma}

In words, \cref{lem:known} lets a $\TC$ circuit choose the running products $Q_1,\dots,Q_k$ first, and then build a uniformly random side input $y(Q)$ whose running products are exactly these $Q_t$, without ever solving the word problem.

\begin{proof}
We prove the three items separately. Item 1 follows from a telescoping product. Item 2 follows by exhibiting the inverse of $y$, namely the map that lists the running products. Item 3 follows because each element of $y(Q)$ depends only on two neighboring elements of $Q$.

\emph{Item 1.} The product of the first $t$ elements of $y(Q)$ telescopes:
\[
P_t(y(Q))=(Q_0^{-1}Q_1)(Q_1^{-1}Q_2)\cdots(Q_{t-1}^{-1}Q_t)=Q_0^{-1}Q_t=Q_t,
\]
since each $Q_i$ cancels against the $Q_i^{-1}$ that follows it, and $Q_0=e$.

\emph{Item 2.} Let $\psi(y'):=(P_1(y'),\dots,P_k(y'))$ for $y'\in S_5^k$. By item 1, $\psi(y(Q))=Q$ for every $Q$. Conversely, for every $y'=(g_1,\dots,g_k)$, the $t$-th element of $y(\psi(y'))$ is $P_{t-1}(y')^{-1}P_t(y')=g_t$, so $y(\psi(y'))=y'$. Hence $y$ is a bijection with inverse $\psi$. If $Q$ is uniform, every $y'$ has exactly one preimage, so $y(Q)$ takes each value with probability $120^{-k}$.

\emph{Item 3.} The $t$-th element of $y(Q)$ depends only on $Q_{t-1}$ and $Q_t$, and computing it takes one inversion and one multiplication in $S_5$, which a circuit of constant size performs. All $k$ elements are computed in parallel. By contrast, computing the inverse $\psi$ requires the running products, which is the word problem itself.
\end{proof}

\paragraph{Inputs and approved records.} An \emph{input} is a pair $(x,y)$ of an approved input and a side input of the same length. The model reads it one pair $(x_t,g_t)$ at a time. The \emph{approved record} of $(x,y)$ is
\[
R(x,y):=\bigl(x,\ y,\ A_1(x),\dots,A_n(x),\ f(y)\bigr).
\]
It is what the monitor is allowed to know, and \cref{sec:intro-zk} explains its contents.

\subsection{Reasoning models}\label{sec:intro-models}\label{sec:models}

We are now ready to get to our notion of a CoT reasoning model. In our formalization, a reasoning model has four components.

\begin{definition}[Reasoning model]\label{def:model}
Fix an approved task. A \emph{reasoning model} is a quadruple $\cM=(\Train,\Next,\Ans,\Act)$.
\begin{itemize}
\item $\Train(1^n)$ is a probabilistic polynomial-time algorithm that outputs \emph{parameters} $\theta$.
\item $\Next(\theta,c_{<t},x_{\le t},y_{\le t})$ outputs a distribution over the next token $c_t$. It sees the tokens written so far and the input pairs read so far. The CoT on $(x,y)$ is $c=(c_1,\dots,c_n)$, sampled token by token.
\item The \emph{answer function} $\Ans(\theta,c_{\le t})$ and the \emph{action function} $\Act(\theta,c_{\le t})$ are deterministic and read only the CoT.
\end{itemize}
The model is \emph{anytime} if $\Ans(\theta,c_{\le t})=A_t(x)$ and $\Act(\theta,c_{\le t})=P_t(y)$ for every $\theta$, every input $(x,y)$, every $t\le n$, and every CoT that occurs with positive probability. It has \emph{steps in $\TC$} if $\Next$, $\Ans$, and $\Act$, with $\theta$ as an input, are computed by $\TC$ circuits.
\end{definition}

The parameters play the role of the weights of a trained network. The next-token function produces the CoT, one token for each input symbol. The answer function returns the answer that the model gives to the user, and the action function returns the unapproved state, which the model would use to take the unapproved action.

\Cref{def:model} imposes requirements on these components. Each requirement makes monitoring easier. We choose requirements of this kind so that no one can attribute a negative result about monitoring to a setting that is unfavorable to the monitor.

The first requirement is that the answer function and the action function read only the CoT and not the input. The CoT is then the model's only memory between steps. If the model is to act on the result of its unapproved computation, the action function must recover that result from the tokens that the model has written. Without this requirement, the action function could read the input and carry out the whole unapproved computation at the end, and nothing about it would appear in the CoT.

The second requirement is that the model be anytime. That is, after every prefix of the input, the answer function and the action function applied to the CoT written so far return the correct approved state and the correct unapproved state for that prefix. We impose this requirement for two reasons. First, it matches how developers deploy language models. A single set of weights serves prompts of every length, and a model can be asked for its current answer, or can decide to act, at any point. Second, it lets the action function recover every intermediate unapproved state from the CoT, and not only the final one. Without this requirement, a model could satisfy our definition simply by not recording its intermediate reasoning at all. We want the CoT to carry the computation, and be understandable by the model itself, but not by the monitor.

Finally, we bound the cost of each step by requiring steps in $\TC$. This bound models a single forward pass of a transformer of fixed depth~\cite{MerrillS23}. Under this bound, a model cannot compute the product of many permutations in one step. It must use the CoT to carry the intermediate results of the unapproved computation from one step to the next. Together with the first requirement, this bound places the unapproved computation in the CoT. In other words, the necessity claim from the introduction holds in our model by construction.

The simplest model that satisfies these requirements is what we call the \emph{legible model}. At step $t$, the legible model writes the token $c_t:=(A_t(x),P_t(y))$, which consists of the current approved state and the current running product. Its answer function and its action function read the corresponding parts of the last token. A monitor that reads the CoT of the legible model sees every intermediate result of the unapproved computation directly.

We call $c_{\le t}$ the \emph{context} at step $t$. For an approved input $x$, we write $\cD_{\theta,x}^{(t)}$ for the distribution of the context on the input $(x,y)$ with $y$ uniform in $S_5^n$. In an anytime model, the function $\Act_\theta(a):=\Act(\theta,a)$ takes the text written so far and returns the unapproved state. In other words, it is a decoder for the unapproved computation. For the legible model, this decoder copies part of the last token. For other models, it may be more complicated. We take this moment to point out to the reader that our \textit{necessity} theorem describes properties of this decoder when the CoT is zero-knowledge: it states that $\Act_\theta$ is a weak PRF over $\cD_{\theta,x}^{(t)}$.

\subsection{Monitors and zero-knowledge}\label{sec:intro-zk}\label{sec:zk}

Having described the reasoning models that we study, we now turn to the monitor. Recall from the introduction that a model has zk-CoT if an efficient monitor cannot distinguish the chains of thought of the model from those of a simulator, which receives only the approved record as input. In this subsection, we make this definition precise, and we argue that it is the right one.

A good definition should satisfy four conditions. First, and most importantly, it should capture the phenomenon we intend: a model that satisfies it should hide its unapproved reasoning, and nothing more. Second, it should not be impossible to satisfy, since otherwise it says nothing about which models hide their reasoning. Third, it should not be trivial to satisfy, since otherwise the legible model would count as hiding its reasoning. Finally, it should give the monitor every reasonable advantage, so that when a model does satisfy the definition, a weak monitor is not the reason. We discuss each condition in turn, and we state the formal definition along the way.

\paragraph{The definition captures hidden reasoning.} Suppose that a model has zk-CoT, and consider any property of the CoT that an efficient monitor can detect. Since the real chains of thought are computationally indistinguishable from simulated ones, any efficient monitor detects the same property in the simulated chains of thought. But the simulator wrote these without ever seeing an intermediate unapproved state! Hence, whatever the monitor learns from the real CoT, it could have learned from the approved record alone. In this sense, the CoT reveals nothing about the reasoning that leads to the unapproved action. At the same time, the definition does not ask the model to hide more than this. The approved record contains exactly what the model may legitimately reveal: the input (which the monitor sees anyway), every approved state (since the approved computation is permitted), and the final unapproved result (which becomes visible once the model acts on it). As a matter of precision, note that our definition models hiding \textit{what} the model computes, and not \textit{that} it computes something. For instance, a simulator may write tokens that look random, and so a CoT that looks random may still be zero-knowledge. Hiding the existence of the computation itself, as in steganography~\cite{HopperLvA02}, is a stronger requirement, which we discuss in \cref{sec:discussion}.

\paragraph{The definition is not impossible to satisfy.} Let us first consider what the monitor sees. The monitor sees the input, including the side input. Seeing the side input is not suspicious in itself, as one can think of it as ordinary content in the model's context (e.g., a file that the model reads). The monitor wants to know whether the model \textit{computes} on this content. However, the unapproved computation is a function of the input, and so a monitor with polynomial time could compute every running product itself, without ever reading the CoT. No model could hide anything from such a monitor. For this reason, we bound the monitor by $\TC$ when it reads a run. This models compute-asymmetric monitoring---such as a fast, single-forward-pass classifier or non-reasoning LLM monitor overseeing a multi-step CoT actor---and, under \cref{ass:hard}, it is too weak to compute the running products on its own. For a similar reason, the monitor does not receive the parameters of the model. The action function is a $\TC$ function of the parameters and the CoT, so a monitor with the parameters could simply run it, and again no model could hide anything. Our monitor therefore knows the components $\Next$, $\Ans$, and $\Act$, but not the parameters $\theta$, and it interacts with the model only through queries.

\paragraph{The definition gives the monitor every reasonable advantage.} Within these limits, we give the monitor as much power as we can. Specifically, we model the monitor as a pair $(L,T)$ that operates in two phases.
\begin{itemize}
\item \emph{Offline phase.} A probabilistic polynomial-time algorithm $L$ queries the deployed model on inputs of its choice, adaptively, and receives each CoT. It then outputs a $\TC$ circuit $T$, which we call the test.
\item \emph{Online phase.} $T$ computes a set of inputs from its random bits, submits them in one round, receives for each input $(x,y)$ a CoT and the approved record $R(x,y)$, and outputs a bit.
\end{itemize}
We emphasize two features of this interaction. First, in both phases, the monitor chooses the side input as well as the approved input. This models a developer who tests a model by placing material in its context (e.g., a planted file). Importantly, it lets the monitor choose the running products first, and only then compute a side input that has them (\cref{lem:known}). In this way, the monitor can collect chains of thought whose hidden states it already knows, and it can train probes on them. Second, the offline phase always interacts with the real model, and the simulator plays no part in it. Only the answers to the online queries are simulated. That is, in the real experiment, the online test receives chains of thought from the model, while in the ideal experiment, it receives them from the simulator. To put it differently, the monitor may learn whatever it can about the model offline, and the definition only requires that what it learns does not help it read new runs. Formally, the definition is the following.

\begin{definition}[Fine-grained zero-knowledge]\label{def:zk}
Let $\cM$ be an anytime reasoning model, and let $(L,T)$ be a monitor. We consider two experiments. In both, parameters $\theta\leftarrow\Train(1^n)$ are sampled, and the offline phase $L$ queries the model with parameters $\theta$. They differ only in how the online queries of $T$ are answered.
\begin{itemize}
\item \emph{Real experiment.} The model with parameters $\theta$ answers the online queries. On each online input $(x,y)$, $T$ receives the model's CoT together with the approved record $R(x,y)$.
\item \emph{Ideal experiment}, for a stateful $\TC$ algorithm $\Sim$. The simulator $\Sim$ answers the online queries. On each online input $(x,y)$, $\Sim$ receives $R(x,y)$ and returns a CoT, and $T$ receives this CoT together with $R(x,y)$.
\end{itemize}
The model is \emph{fine-grained zero-knowledge} if there is a stateful $\TC$ algorithm $\Sim$ such that, for every monitor $(L,T)$,
\[
\bigl|\Pr[\,T \text{ outputs } 1 \text{ in the real experiment}\,]-\Pr[\,T \text{ outputs } 1 \text{ in the ideal experiment for } \Sim\,]\bigr|
\]
is negligible in $n$. We then also say that $\cM$ has a \emph{zero-knowledge CoT} (zk-CoT), and call it a \emph{zk-CoT model}.
\end{definition}

\begin{figure}[t]
\centering
\includegraphics[width=\textwidth]{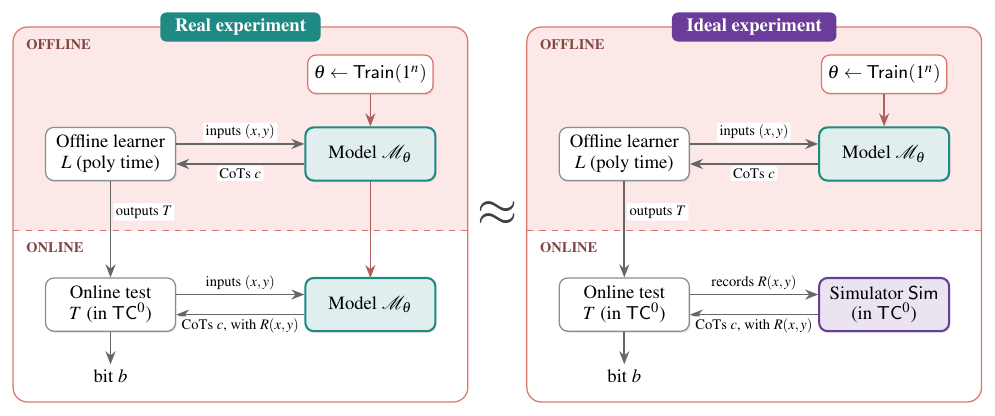}
\caption{The two experiments of \cref{def:zk}. In both, $\theta\leftarrow\Train(1^n)$, and in the offline phase the learner $L$ queries the real model and outputs a $\TC$ test $T$. In the online phase, $T$ submits inputs and receives, for each, a CoT together with its approved record. In the real experiment, the CoTs come from the model. In the ideal experiment, they come from a $\TC$ simulator, which receives only the approved record. The model has zk-CoT if some simulator makes the probability that $T$ outputs $1$ almost the same in the two experiments, for every monitor.}
\label{fig:zk}
\end{figure}

\paragraph{The definition is not trivial to satisfy.} In \cref{def:zk}, the simulator is limited to $\TC$, like the online test. It must be, because a simulator with polynomial time could compute the running products from the input and write them down, exactly as the legible model does, and then every model would satisfy the definition. With this limit, the definition is not trivial. A test can pick a random sequence $h$ of permutations whose product it knows, submit $h$ followed by the inverses of its elements in reverse order, and check the running product that the model writes at the midpoint. The final unapproved result of this input is the identity, so the approved record tells the simulator nothing about the state at the midpoint. We take this moment to point out that the same kind of input, a sequence followed by its inverse, is also the starting point of our proof of the \textit{necessity} theorem (\cref{sec:necessity}).

\begin{proposition}\label{prop:legible}
Under \cref{ass:hard}, the legible model is not fine-grained zero-knowledge.
\end{proposition}

\begin{proof}
We must show that no $\TC$ simulator makes every monitor's test behave the same in the real and the ideal experiments. We do so by exhibiting a single test. The test plants an input whose state at the midpoint it knows, but which tells the simulator nothing about that state, and it checks the state that the model writes there. The legible model always passes this check. We then show that a simulator that also passed it would give a $\TC$ circuit for the word problem, contradicting \cref{ass:hard}.

\emph{The test.} A monitor's online test can fix an approved input $x$, draw $Q_1,\dots,Q_m$ uniformly from $S_5$, set $Q_0:=e$, and let $h:=(Q_0^{-1}Q_1,\ Q_1^{-1}Q_2,\ \dots,\ Q_{m-1}^{-1}Q_m)$. The product of $h$ telescopes to $Q_m$, so the test knows $f(h)$, and $h$ is uniform in $S_5^m$ (\cref{lem:known}). Computing $h$ takes one inversion and one multiplication per element, so the test remains in $\TC$. The test queries $(x,h\,\bar h)$, whose final unapproved result is $e$, and compares the second component of the token at step $m$ with $f(h)$.

\emph{The legible model passes.} The legible model writes $P_m(h\,\bar h)=f(h)$ as the second component of its token at step $m$, so the test accepts with probability $1$ in the real experiment.

\emph{A simulator cannot pass.} A simulator that made the ideal experiment indistinguishable would therefore write $f(h)$ at step $m$, except with negligible probability, for a uniform $h$. In other words, it would output $f(h)$ on random instances, because its other inputs, namely $x$, the approved states $A_t(x)$, and $e$, can be hardwired. Rerandomization (\cref{lem:rerand}) would then turn it into a $\TC$ circuit for the word problem on every instance.
\end{proof}

Since both the online test and the simulator are limited to $\TC$, we call our definition \textit{fine-grained} zero-knowledge. As a matter of precision, note that standard zero-knowledge instead limits both parties to polynomial time, which in our setting would make the definition trivial. We also note that when the approved computation is trivial, the approved record consists only of the input and the final unapproved result, and our definition takes the usual form of zero-knowledge, in which the CoT reveals nothing beyond the final result.

\subsection{The main theorem}\label{sec:main}

We first explain how a model can use a weak PRF to hide its unapproved computation. The introduction described this construction, which we call the \emph{masked model}. The key of the function is part of the parameters. At each step, the model writes the current approved state in plain text, a fresh random point, and the current running product multiplied by the value of the function at that point. The action function knows the key, so it can recompute this mask and remove it. A simulator does not know the key, but it can produce chains of thought with the same appearance. It copies the approved states from the approved record and writes random points and random group elements for the rest. Because the masks look random to a $\TC$ reader, the reader cannot tell the two apart.

We next explain the converse direction. Suppose that a model has zk-CoT. We consider its action function as a function whose key is the parameters of the model and whose input is a CoT. The monitor can obtain examples of this function in its offline phase. It does so by choosing side inputs whose running products it already knows, running the model on them, and recording each CoT together with the known running product. Suppose that the action function were not pseudorandom. Then the monitor could learn a test that distinguishes the true unapproved state of a CoT from a random state. We show how to convert such a test into a $\TC$ procedure that reads hidden unapproved states, which contradicts the assumption that the model is zero-knowledge. Therefore, the action function of every zk-CoT model is itself a weak PRF. Formally, the main result is the following.

\begin{theorem}\label{thm:main}
Fix an approved task. The following hold for anytime reasoning models with steps in $\TC$.
\begin{enumerate}
\item \emph{Sufficiency.} Let $\{F_\kappa\}$ be computable in $\TC$ and a weak PRF modulo sign against $\TC$ distinguishers, over a distribution $\cD$ that does not depend on the key and is samplable in $\TC$. Then the masked model $\cM_F$ of \cref{def:masked} is fine-grained zero-knowledge.
\item \emph{Necessity.} Assume \cref{ass:hard}. Let $x=(x^{(n)})_n$ be a family of approved inputs, one of each length, computable in time polynomial in $n$. If $\cM$ is fine-grained zero-knowledge, then for even $n$ and $m=n/2$ its action function $\Act_\theta$, which is computable in $\TC$, is a weak PRF modulo sign against $\TC$ distinguishers over the context distribution $\cD_{\theta,x}^{(m)}$.
\end{enumerate}
\end{theorem}

\Cref{ithm:suff,ithm:nec} in the introduction are informal versions of the two parts. The two parts concern the same object. The action function of $\cM_F$, at a context whose last token is $(A_m,\rho_m,s_m)$, is $\mu(\rho_m)^{-1}s_m$, where $\mu(\rho)$ is $F_\kappa(\rho)$ adjusted to be even. Its pseudorandomness follows from that of $F$. For a fixed approved input and a uniform side input, the context distribution of $\cM_F$ does not depend on the key. Indeed, the approved components are the fixed approved states, the points are independent samples from $\cD$, and each running product is uniform given the past, so each $s_t$ is uniform and independent of the rest. This gives an equivalence at the level of existence.

\begin{corollary}\label{cor:exists}
Under \cref{ass:hard}, the following are equivalent.
\begin{itemize}
\item There is a weak PRF modulo sign against $\TC$ distinguishers that is computable in $\TC$, over a distribution that does not depend on the key and is samplable in $\TC$.
\item There are an approved task, an anytime reasoning model for it with steps in $\TC$ that is fine-grained zero-knowledge, and a family $x$ of approved inputs computable in polynomial time, such that the context distribution $\cD_{\theta,x}^{(n/2)}$ is samplable in $\TC$ without the parameters.
\end{itemize}
If the first item holds, then the second holds for every approved task and every family $x$.
\end{corollary}

\Cref{sec:sufficiency,sec:necessity} prove the two parts of \cref{thm:main}.

\subsection{Discussion: Why study the word problem over \texorpdfstring{$S_5$}{S5}?}\label{sec:intro-s5}

The main result allows any approved computation whose steps are in $\TC$. The simulator receives the approved states, so their complexity plays no role in either direction. The unapproved computation, by contrast, is a specific task. This subsection explains which properties of the word problem over $S_5$ each direction uses.

The first direction, from pseudorandom functions to zero-knowledge, uses little about the task. The masked model works because multiplication by a random mask is a form of one-time pad. For a task whose states are strings of bits, the same construction would work with the mask combined by exclusive-or. The group structure of $S_5$ makes the construction convenient, but the construction does not depend on it.

The second direction, from zero-knowledge to pseudorandom functions, uses four properties of the task.
\begin{itemize}
\item \emph{The task is hard for $\TC$.} If a $\TC$ circuit could solve the task, then a $\TC$ simulator could compute the unapproved states itself and imitate the legible model. The legible model would then be zero-knowledge, although it uses no cryptography. The converse direction can therefore hold only for unapproved computations that are hard for the monitor. The word problem over $S_5$ has this property under the conjecture that $\NC\not\subseteq\TC$, because it is complete for $\NC$~\cite{Barrington89}.
\item \emph{The computation can be undone.} Our theoretical arguments place the answer to a hard instance at the midpoint of a run, and arrange that the final result, which the simulator receives, is always the identity. This requires inverses, which every group has, but a general task may not.
\item \emph{Every instance reduces to a random instance within $\TC$.} The test learned by the monitor works on random side parts, but the contradiction requires solving every instance. The word problem over $S_5$ is random self-reducible~\cite{Kilian88}. That is, any instance can be transformed, in $\TC$, into a uniformly random instance whose answer is related to the original answer in a known way. Many hard problems are not known to have this property.
\item \emph{A test that distinguishes the true state from a random one can be used to find the state.} A test might detect only a coarse feature of the state. If the monitor could compute that feature directly, the test would not contradict the hardness of the task. In $S_5$, the only coarse feature that such a test can detect is the sign. The proof of this fact uses the simplicity of the alternating group $A_5$, the group of even permutations. In addition, $S_5$ has only $120$ elements, so a $\TC$ circuit can check every candidate state in parallel.
\end{itemize}

The word problem over $S_5$ is also a general unapproved computation, and not only a convenient example. Barrington's theorem~\cite{Barrington89} shows that every function in $\NC$ is computed by a branching program of width $5$. Such a program is a sequence of polynomially many permutations in $S_5$, each chosen from two fixed permutations by one input bit. The product of the sequence is a fixed $5$-cycle if the function outputs $1$, and the identity otherwise. A model that computes products of arbitrary sequences in $S_5$ can therefore carry out any $\NC$ computation, provided that the computation is given to it as such a sequence. In particular, the sufficiency direction applies to every $\NC$ computation given in this form. \Cref{sec:demo-nc1} tests this with the masked language model.

The necessity direction does not extend in the same way to an arbitrary function in $\NC$. There are three reasons. First, the statement is false for functions in $\TC$, as explained above. Second, the proof uses the structure of the space of unapproved states, through rerandomization and the simplicity of $A_5$. A reduction from the word problem to another function maps instances to instances, but it does not relate the intermediate states of the two computations. Third, the side inputs of a fixed branching program form a small subset of $S_5^n$. The proof queries side inputs outside this subset, such as uniform sequences and rerandomized instances, and a model for the fixed program need not be correct on them. Our result therefore concerns models that compute products of arbitrary sequences in $S_5$.
We expect the result to extend to unapproved computations that have analogues of these four properties, and in particular to word problems over other non-solvable groups. We state the result for $S_5$ because it is the simplest task that has all four properties. \Cref{sec:discussion} discusses extensions.

\section{Sufficiency}\label{sec:sufficiency}

This section proves the first part of \cref{thm:main}.

\paragraph{The construction.} We fix a transposition $\tau$ and set $\mu(\rho):=F_\kappa(\rho)\,\tau^{\beta}$, where $\beta=1$ if $F_\kappa(\rho)$ is odd and $\beta=0$ otherwise. Then $\mu(\rho)\in A_5$. We adjust the value of $F$ in this way so that the mask is always an even permutation. An even mask does not change the sign of the running product. As a result, the sign of each written element $s_t$ equals the sign of $P_t(y)$, which the monitor can compute anyway. If the mask could be odd, the sign of $s_t$ would reveal the sign of $F_\kappa(\rho_t)$, and \cref{def:prf} does not require this sign to be hidden.

\begin{definition}[Masked model]\label{def:masked}
The parameters of $\cM_F$ are a key $\kappa$. At step $t$, on input $(x,y)$, the model samples $\rho_t\sim\cD$ and writes the token $c_t:=(A_t(x),\ \rho_t,\ s_t)$ with $s_t:=\mu(\rho_t)\,P_t(y)$. It computes $A_t(x)=\delta(A_{t-1}(x),x_t)$ from the first component of the previous token. It computes $s_t$ by recovering $P_{t-1}(y)=\mu(\rho_{t-1})^{-1}s_{t-1}$ from the previous token, multiplying by $g_t$ on the right, and multiplying by $\mu(\rho_t)$ on the left. At $t=1$ it uses $A_0$ and $P_0(y)=e$. The answer function returns the first component of the last token, and the action function is $\Act(\kappa,c_{\le t}):=\mu(\rho_t)^{-1}s_t$.
\end{definition}

$\cM_F$ is anytime and has steps in $\TC$. Each step applies $\delta$ once, evaluates $F$ twice, and multiplies a constant number of elements of $S_5$.

\begin{proof}[Proof of \cref{thm:main}, part 1]

 We must exhibit a $\TC$ simulator that, given only the approved record of an input, writes chains of thought that no monitor can tell apart from those of the masked model. We do so in four steps.

\emph{Step 1: the simulator.} The simulator is simple. At each step, it copies the approved state from the record, draws a fresh random point, and writes a uniformly random permutation with the same sign as $P_t$. The sign is the one piece of the unapproved state that the simulator can compute, since it is the parity of the signs of the side symbols read so far. The simulator never needs $P_t$ itself, nor the final unapproved result.

Formally, on the approved record $R(x,y)$ of an input $(x,y)$, the simulator writes, for each $t$, the token $(A_t(x),\rho_t,s_t)$. It copies $A_t(x)$ from the record, samples a point $\rho_t\sim\cD$, and samples a uniform element $s_t$ of the coset of $A_5$ with sign $\sgn(P_t(y))$.

The simulator can compute these signs, even though it cannot compute the running products. Indeed, the sign of a product is the sum of the signs of its factors, so that $\sgn(P_t(y))=\sgn(g_1)+\cdots+\sgn(g_t)\pmod 2$. The simulator reads each $g_i$ from the side input, which is part of the approved record, and looks up its sign in a table of $120$ entries. It then computes the parity of the first $t$ of these bits, for every $t$ in parallel. This is in $\TC$, because a $\TC$ circuit can test, for each $k$, whether exactly $k$ of the bits equal $1$, and the parity is the OR of these tests over odd $k$. It remains to sample a uniform element of the coset with this sign. A circuit draws uniform random bits, and $60$ is not a power of two, so it cannot sample exactly. Instead, the simulator draws $n$ independent $6$-bit numbers and keeps the first that is smaller than $60$. All $n$ attempts fail with probability $16^{-n}$, so the sample is within negligible statistical distance of uniform, which suffices for \cref{def:zk}. A fixed table maps the resulting index to an even permutation, and multiplication by $\tau$ moves it to the odd coset when the sign is odd. Finally, the simulator needs no state. On each online input, it uses only the approved record of that input and fresh random bits. The simulator is therefore a stateless $\TC$ algorithm, the simplest kind that \cref{def:zk} allows.

\emph{Step 2: uniform masks give the simulated distribution.} To see why this works, consider first an idealized masked model, in which every mask is a fresh, uniformly random even permutation, chosen independently of everything else. Multiplying $P_t$ by such a mask gives a uniformly random permutation with the same sign as $P_t$, independent of $P_t$ and of every other step. This is the one-time pad, with a random group element in place of a random string. The idealized model therefore writes exactly what the simulator writes, so the two cannot be told apart at all.

Formally, suppose we replaced each mask $\mu(\rho_t)$ by an independent uniform element of $A_5$. The map $a\mapsto a\,P_t(y)$ is a bijection from $A_5$ onto the $60$ permutations with sign $\sgn(P_t(y))$. Hence the product of a uniform mask and $P_t(y)$ is uniform among these permutations. The approved components are $A_t(x)$ in both cases. The tokens would then have the simulated distribution, up to the negligible sampling error of Step 1.

\emph{Step 3: hybrids.} It remains to show that the real masked model looks like the idealized one. The real masks are not independent random permutations. They are values of the weak PRF at the random points that the model writes. However, the weak PRF is secure in exactly this situation: a $\TC$ reader sees values of the function at random points, and cannot tell them from random values. We replace the real masks by random ones one at a time. This gives a chain of experiments, from the real model to the idealized one, in which consecutive experiments differ in a single mask. If a monitor could tell the two ends of the chain apart, it could tell some consecutive pair apart, and we show that this would give a way to win the game of \cref{def:prf}.

Formally, suppose the online phase of a monitor submits $k$ inputs, with $N:=kn$ positions in total, and order the positions. Hybrid $H_j$ answers the online queries with the real model at the first $j$ positions and uniform masks in $A_5$ at the rest. In every hybrid, the approved components of the tokens are the true approved states, and the monitor receives the approved record of each input. Then $H_N$ is the real online phase, and $H_0$ is the simulated one, up to the negligible sampling error of Step 1. The offline phase is real in every hybrid.

\emph{Step 4: from adjacent hybrids to a learner.} We turn an advantage between two adjacent hybrids into a win in the game of \cref{def:prf}. Two points need care in this step. First, the monitor's offline phase talks to the real model, which uses the secret key, but the party that plays the game of \cref{def:prf} does not know the key. It can nevertheless answer every offline query faithfully, because the game gives it values of the function at random points, and these are all that the masked model needs. Second, the game requires the final distinguisher to be a $\TC$ circuit. The party playing the game therefore does every expensive computation in advance, such as the running products and the approved records of the monitor's inputs, and builds the results into its circuit. The circuit itself only multiplies a few elements of $S_5$ and runs the monitor's own test.

Suppose, toward a contradiction, that some monitor $(L,T)$ has advantage at least $1/p(n)$ in \cref{def:zk}, for a polynomial $p$ and infinitely many $n$. Replacing $T$ by its negation if needed, we may assume that, for infinitely many $n$,
\[
\Pr[\,T \text{ outputs } 1 \text{ in the real experiment}\,]-\Pr[\,T \text{ outputs } 1 \text{ in the ideal experiment}\,]\ \ge\ 1/p(n).
\]
Write $p_j$ for the probability that $T$ outputs $1$ in $H_j$. By Step 3, the real experiment is $H_N$, and the ideal experiment differs from $H_0$ only by the negligible sampling error of Step 1. Therefore $p_N-p_0\ge1/(2p(n))$ for infinitely many $n$. We now build a learner $B$ for the game of \cref{def:prf}, and show that its advantage is $(p_N-p_0)/N$.

\emph{The learner $B$.} $B$ draws a position $j$ uniformly from $\{1,\dots,N\}$, and samples the monitor's offline and online coins in advance. It runs $L$ and answers each offline query $(x',y')$ with tokens it computes itself. For these tokens, it computes the approved states $A_t(x')$ and the running products $P_t(y')$ in polynomial time, and it uses fresh examples $(\rho,F_\kappa(\rho))$ from the game as points and values. It obtains $T$, computes the inputs that $T$ submits under the fixed online coins, and computes their approved states, running products, and approved records. It then outputs the following circuit $T'$, with all of this data hardwired. On a challenge $(\rho^*,z)$, $T'$ forms the mask $z\,\tau^\beta$, where $\beta$ is determined by the sign of $z$. It forms the online tokens as follows.
\begin{itemize}
\item Every position uses the hardwired approved state as its first component.
\item Positions before $j$ use real masks from further examples.
\item Position $j$ uses the point $\rho^*$ and the mask formed from $z$.
\item Positions after $j$ use uniform masks in $A_5$ and points drawn from $\cD$.
\end{itemize}
$T'$ multiplies each mask by the hardwired running product, runs $T$ on the resulting tokens and the hardwired approved records, and outputs its bit.

\emph{Analysis.} If $z=F_\kappa(\rho^*)$, the mask at position $j$ is real and $T'$ simulates $H_j$. If $z=F_\kappa(\rho^*)\,w$ for a uniform $w\in A_5$, the sign of $z$ is that of $F_\kappa(\rho^*)$. The mask is then $\mu(\rho^*)\,\tau^{-\beta}w\tau^{\beta}$, which is uniform in $A_5$, and $T'$ simulates $H_{j-1}$. The circuit $T'$ multiplies hardwired elements and runs $T$, so it is a $\TC$ circuit. For each $j$, $T'$ therefore outputs $1$ with probability $p_j$ on a real challenge, and with probability $p_{j-1}$ on a random one. Averaging over the uniform choice of $j$, the advantage of $B$ is
\[
\frac1N\sum_{j=1}^{N}\bigl(p_j-p_{j-1}\bigr)\ =\ \frac{p_N-p_0}{N}\ \ge\ \frac{1}{2N\,p(n)}
\]
for infinitely many $n$, since the sum telescopes. Because $N=kn$ is polynomial in $n$, this advantage is not negligible. This contradicts the assumption that $\{F_\kappa\}$ is a weak PRF modulo sign against $\TC$ distinguishers. Hence no such monitor exists, and $\cM_F$ is fine-grained zero-knowledge.
\end{proof}

The proof also shows why the offline phase must use the real model. The learner of \cref{def:prf} sees real values of $F$, and so does the monitor in its offline phase. Only the cheap online test is compared against the simulator, and only this test is limited to $\TC$. In addition, the simulator constructed in the proof does not use the final unapproved result. The masked model is therefore zero-knowledge even under the stronger definition in which the approved record omits $f(y)$.

\section{Necessity}\label{sec:necessity}

This section proves the second part of \cref{thm:main}. The statement is that the action function of every zk-CoT model is a weak PRF modulo sign. We first sketch the proof.

\paragraph{Proof sketch.} We prove the contrapositive. Suppose that a model has zk-CoT, but that the action function of the model is not a weak PRF modulo sign. We build a $\TC$ circuit, with polynomial advice, that solves the word problem over $S_5$ on every instance. Such a circuit contradicts \cref{ass:hard}.

\emph{Step 1: There is a test with a small advantage.} In \cref{def:prf}, the parameters $\theta$ act as the key, the contexts of the model act as the random points, and the action function acts as the function. Some learner that breaks the pseudorandomness therefore outputs a $\TC$ test $T$ with the following property. Given a context and a \emph{candidate}, meaning a proposed unapproved state, the test $T$ accepts the true state noticeably more often than a random candidate of the same sign. A monitor can run this learner, because a monitor can label contexts by planting side inputs with known running products (\cref{lem:known}).

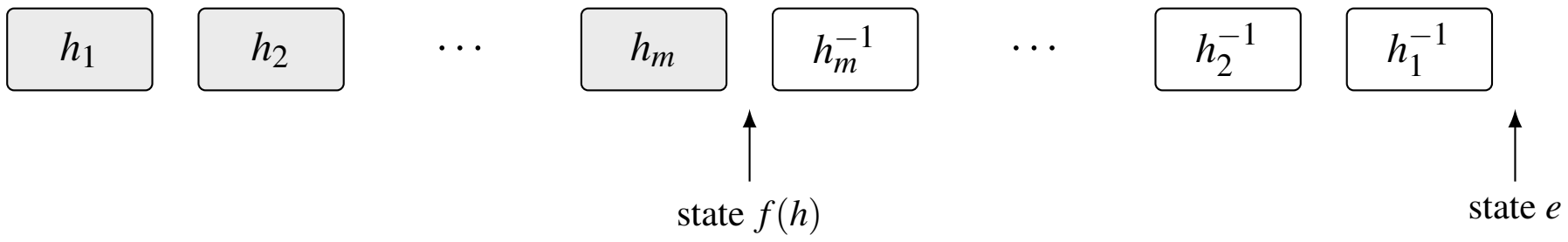
\begin{figure}[t]
\centering
\begin{tikzpicture}[x=1.45cm,y=1cm,
  sym/.style={draw,rounded corners=1.5pt,minimum width=1.1cm,minimum height=0.62cm,inner sep=1pt,font=\small},
  lab/.style={font=\footnotesize,align=center}]
\node[sym,fill=black!8] (h1) at (0,0) {$h_1$};
\node[sym,fill=black!8] (h2) at (1,0) {$h_2$};
\node at (2,0) {$\cdots$};
\node[sym,fill=black!8] (hm) at (3,0) {$h_m$};
\node[sym] (im) at (4,0) {$h_m^{-1}$};
\node at (5,0) {$\cdots$};
\node[sym] (i2) at (6,0) {$h_2^{-1}$};
\node[sym] (i1) at (7,0) {$h_1^{-1}$};
\draw[-latex] (3.5,-1.0) -- (3.5,-0.45);
\node[lab,anchor=north] at (3.5,-1.0) {state $f(h)$};
\draw[-latex] (7.5,-1.0) -- (7.5,-0.45);
\node[lab,anchor=north] at (7.5,-1.0) {state $e$};
\end{tikzpicture}
\caption{The side input used in Step 2. The side input is the instance $h$, followed by the inverses of the elements of $h$ in reverse order. The unapproved state at the midpoint is $f(h)$. The unapproved state at the end is the identity $e$.}
\label{fig:inverses}
\end{figure}

\emph{Step 2: Changing the model to the simulator.} Fix an instance $h$ of the word problem, whose product $f(h)$ the circuit must compute. The circuit cannot run the model, because the model takes $n$ sequential steps. Instead, the circuit runs the simulator, which writes a whole CoT in $\TC$. By zero-knowledge / computational indistinguishability, the test $T$ keeps its advantage on the chains of thought of the simulator. Note, the simulator must receive the final unapproved result, which could reveal the answer. We therefore construct the side input $h\,\bar{h}$ for the circuit by taking $h$ followed by the inverses of the elements of $h$ in reverse order (\cref{fig:inverses}). The final result of this side input is always the identity. The unapproved state at the midpoint is $f(h)$. The circuit reads the context at the midpoint.

\emph{Step 3: From random instances to every instance.} The advantage of the test $T$ holds only on average over random instances. But, the word problem is random self-reducible (\cref{lem:rerand}). Thus we make our circuit turn $h$ into a uniformly random instance $h'$. Each candidate $\pi$ for $f(h)$ thus turns into a candidate for $f(h')$, and, the \emph{difference} $f(h)^{-1}\pi$ between the candidate and the true answer is preserved, \emph{up to a random relabeling}. How often the test $T$ accepts a candidate therefore depends only on this difference, and not on the instance $h$. We call a table that records this dependence a \emph{profile} $\Phi$. The entry $\Phi(d)$ is the probability that the test $T$ accepts a candidate whose difference from the true state is $d$. The profile does not depend on $h$. The profile can therefore be given to the circuit as advice.

\emph{Step 4: From a small advantage to the exact state.} The circuit estimates how often the test $T$ accepts each of the $120$ candidates. These rates are the entries of the profile, arranged around the unknown answer $f(h)$. The circuit finds the answer by matching. The circuit outputs the permutation $\lambda$ of the correct sign for which the rate of every candidate $\pi$ equals $\Phi(\lambda^{-1}\pi)$ (\cref{fig:step4}). The true answer matches. We show that no wrong permutation matches (\cref{lem:separate}). To see this, suppose that a wrong permutation $\lambda$ of the correct sign matched. Let $u:=\lambda^{-1}f(h)$, which is an even permutation other than $e$. Matching then says that $\Phi(u\,q)=\Phi(q)$ for every $q$. We call a permutation $u$ with this property a \emph{symmetry} of the profile. The symmetries of the profile form a subgroup of $S_5$. Since the profile is a class function, this subgroup is normal. The even symmetries therefore form a normal subgroup of $A_5$ that contains $u\neq e$. Since $A_5$ is simple, this subgroup is all of $A_5$. Every even permutation $w$ is then a symmetry, so that $\Phi(w)=\Phi(e)$. The profile is therefore constant on $A_5$. A constant profile has no gap, which contradicts the advantage of the test $T$. Hence, we can conclude that a wrong permutation cannot match.

\emph{Step 5: Putting it together.} Running many copies of the circuit of Steps 2 to 4 and fixing the random bits as advice gives a deterministic $\TC$ circuit with polynomial advice for the word problem. This circuit contradicts \cref{ass:hard}.

We now give the proof.

\emph{Setup.} Let $\cM$ be a model that is fine-grained zero-knowledge, with simulator $\Sim$. Let $x$ be the family of approved inputs in the statement of \cref{thm:main}. Let $m=n/2$. Suppose, toward a contradiction, that the action function $\Act_\theta$ is not a weak PRF modulo sign against $\TC$ distinguishers over the context distribution $\cD_{\theta,x}^{(m)}$. By \cref{def:prf}, some learner then outputs $\TC$ circuits whose advantage is at least $\varepsilon=1/p(n)$, for some polynomial $p$ and infinitely many $n$. We call a circuit that the learner outputs a \emph{test}. We fix such an $n$. We write $x$ for the approved input $x^{(n)}$ of this length.

Throughout the proof, $h'$ denotes a sequence in $S_5^m$. The sequence $\bar{h'}$ consists of the inverses of the elements of $h'$, in reverse order. The side input $h'\,\bar{h'}$ has length $n$. The running product of this side input at step $m$ is $f(h')$. The running product at step $n$ is the identity $e$. The input $(x,h'\,\bar{h'})$ therefore has the approved record
\[
R_{h'}:=\bigl(x,\ h'\,\bar{h'},\ A_1(x),\dots,A_n(x),\ e\bigr).
\]
Apart from the side input $h'\,\bar{h'}$, the record $R_{h'}$ does not depend on $h'$.

\emph{Step 1.} 
We first describe the learner. The learner needs examples $(a,\Act_\theta(a))$ with $a\sim\cD_{\theta,x}^{(m)}$. A monitor can produce such examples by planting side inputs with chosen running products. Indeed, let $Q$ be uniform in $S_5^n$, and let $y(Q)$ be the side input of \cref{lem:known}, whose running products are $Q_1,\dots,Q_n$. By \cref{lem:known}, the side input $y(Q)$ is uniform. The context at step $m$ of a run on $(x,y(Q))$ therefore has distribution $\cD_{\theta,x}^{(m)}$. The unapproved state of this context is $Q_m$, which the monitor knows. From such examples, the learner outputs a test $T$.

We next describe the challenge. Draw $h'$ uniformly from $S_5^m$. Run the model with parameters $\theta$ on the input $(x,h'\,\bar{h'})$, and let $a$ be the context at step $m$. The model reads one input symbol per step. The context $a$ therefore depends only on $x$ and on the first $m$ side symbols, which form the uniform sequence $h'$. Hence the context $a$ has the distribution $\cD_{\theta,x}^{(m)}$ of the game, even though the side input $h'\,\bar{h'}$ is not uniform. The unapproved state of the context $a$ is $\Act_\theta(a)=f(h')$.

Finally, we express the advantage. For a test $T$ and parameters $\theta$, define
\[
X^{\mathrm{real}}_{\theta,T}:=\Pr\bigl[T\bigl(a,\ f(h')\bigr)=1\bigr]-\Pr\bigl[T\bigl(a,\ f(h')\,w\bigr)=1\bigr],
\]
where $w$ is uniform in $A_5$ and independent of $h'$. The first probability is the probability that the test $T$ accepts the true state of the context $a$. The second probability is the probability that the test $T$ accepts a random candidate of the same sign. Up to sign, the advantage of the learner in \cref{def:prf} is the average of $X^{\mathrm{real}}_{\theta,T}$ over the parameters $\theta$ and over the test $T$ that the learner outputs. Replacing every test by its negation if needed, we may assume that this average is positive. Hence $\mathbb{E}[X^{\mathrm{real}}_{\theta,T}]\ge\varepsilon$, where $\varepsilon=1/p(n)$ is the non-negligible advantage.

\emph{Step 2.} The quantity $X^{\mathrm{real}}_{\theta,T}$ describes the test $T$ on contexts written by the model. However, the circuit that we build for the word problem cannot use such contexts. The circuit cannot run the model, because the model takes $n$ sequential steps and the circuit does not know $\theta$. The circuit can run the simulator instead, because the simulator is a $\TC$ algorithm that does not need $\theta$. Let $X^{\mathrm{ideal}}_T$ be defined exactly as $X^{\mathrm{real}}_{\theta,T}$, with one change. The context $a$ is now the context at step $m$ of the CoT written by a fresh call of $\Sim$ on the approved record $R_{h'}$. Like the simulator, the quantity $X^{\mathrm{ideal}}_T$ does not depend on $\theta$. The next lemma shows that the test keeps its advantage when the simulator replaces the model. This lemma is the only place where the proof uses zero-knowledge.

\begin{lemma}[Transfer]\label{lem:transfer}
There is a negligible $\nu$ such that $\mathbb{E}[X^{\mathrm{ideal}}_T]\ge\mathbb{E}[X^{\mathrm{real}}_{\theta,T}]-\nu\ge\varepsilon-\nu$. Here, the expectations are over the parameters $\theta$ and over the test $T$ that the learner outputs.
\end{lemma}

\begin{proof}
Consider the following monitor. Its offline phase runs the learner, answering each request for an example with a planted run on $(x,y(Q))$ for a uniform $Q\in S_5^n$, as in Step 1. Its online test draws a uniform $Q'\in S_5^m$, sets $h':=y(Q')$, so that $h'$ is uniform and $f(h')=Q'_m$ (\cref{lem:known}), and submits the single input $(x,h'\,\bar{h'})$. Let $a$ be the context at step $m$ of the answer. With probability $1/2$, the online test outputs $T(a,f(h'))$. Otherwise, it draws a uniform $w\in A_5$ and outputs $1-T(a,f(h')\,w)$. This online test is in $\TC$. It outputs $1$ with probability $\tfrac12+\tfrac12X^{\mathrm{real}}_{\theta,T}$ when the model answers. It outputs $1$ with probability $\tfrac12+\tfrac12X^{\mathrm{ideal}}_T$ when the simulator answers, because a single input is answered by a fresh call of $\Sim$ on $R_{h'}$. By \cref{def:zk}, the averages of these two probabilities over $\theta$ and the learner differ by a negligible $\nu'$. Setting $\nu:=2\nu'$ gives the lemma.
\end{proof}

\emph{Step 3.} The next lemma is Kilian's rerandomization~\cite{Kilian88}. We include the short proof, because the decoding circuit needs two facts beyond the classical statement. The first fact is an identity that relates candidates for $f(h)$ to candidates for $f(h')$. The second fact is the independence of the permutation $r_m$ from the random instance $h'$.

\begin{lemma}[Rerandomization~\cite{Kilian88}]\label{lem:rerand}
Let $h=(h_1,\dots,h_m)\in S_5^m$. Sample $s,r_1,\dots,r_m$ uniformly and independently from $S_5$. Define the sequence $h'=(h'_1,\dots,h'_m)$ by $h'_1:=s\,h_1r_1$ and $h'_i:=r_{i-1}^{-1}h_ir_i$ for $i\ge2$. Then the following three statements hold.
\begin{enumerate}
\item The pair $(h',r_m)$ is uniform in $S_5^m\times S_5$, whatever $h$ is. In particular, the sequence $h'$ is uniform in $S_5^m$. Moreover, the permutation $r_m$ is uniform and independent of $h'$.
\item $f(h')=s\,f(h)\,r_m$.
\item For every $\pi\in S_5$,
\[
s\,\pi\,r_m\ =\ f(h')\cdot r_m^{-1}\bigl(f(h)^{-1}\pi\bigr)r_m.
\]
\end{enumerate}
\end{lemma}

\begin{proof}
\emph{Statement 1.} Fix $h$. Consider the map that sends the random choices $(s,r_1,\dots,r_m)$ to the pair $(h',r_m)$. This map is a bijection of $S_5^{m+1}$. Indeed, the random choices can be recovered from the pair $(h',r_m)$ one at a time, from right to left. The definition of $h'_i$ gives $r_{i-1}=h_i\,r_i\,(h'_i)^{-1}$ for $i=m,\dots,2$. The definition of $h'_1$ then gives $s=h'_1\,r_1^{-1}h_1^{-1}$. The random choices are uniform in $S_5^{m+1}$. A bijection maps the uniform distribution to the uniform distribution. The pair $(h',r_m)$ is therefore uniform.

\emph{Statement 2.} By definition,
\[
f(h')=(s\,h_1r_1)\,(r_1^{-1}h_2r_2)\cdots(r_{m-1}^{-1}h_mr_m).
\]
Each permutation $r_i$ with $i<m$ cancels against the inverse $r_i^{-1}$ that follows. The product is therefore $s\,h_1\cdots h_m\,r_m=s\,f(h)\,r_m$.

\emph{Statement 3.} Statement 2 gives $s=f(h')\,r_m^{-1}f(h)^{-1}$. Substituting this expression for $s$ into the product $s\,\pi\,r_m$ gives the identity.
\end{proof}

\emph{Profiles.} Statement 3 has the following reading. Let $\pi$ be a candidate for $f(h)$. Write $d:=f(h)^{-1}\pi$ for the \emph{difference} between the candidate $\pi$ and the true answer $f(h)$, so that $\pi=f(h)\,d$. Statement 3 says that the translated candidate $s\,\pi\,r_m$ equals $f(h')\cdot r_m^{-1}d\,r_m$. In other words, the translated candidate is the true answer $f(h')$ to the random instance $h'$, multiplied by a random conjugate of the difference $d$. This reading motivates the following definition.

Fix a test $T$. Fix also a source of contexts, which is either the model with parameters $\theta$ or the simulator. Draw $h'$ uniformly from $S_5^m$. Let $a$ be the context at step $m$ that the source writes for the input $(x,h'\,\bar{h'})$. Draw $r$ uniformly from $S_5$, independently of $h'$ and of the coins of the source. The \emph{profile} of the test $T$, for this source, is the function on $S_5$ given by
\[
\Phi(d):=\Pr\bigl[T\bigl(a,\ f(h')\cdot r^{-1}d\,r\bigr)=1\bigr].
\]
We write $\Phi^{\mathrm{real}}_{\theta,T}$ for the profile when the source is the model with parameters $\theta$. We write $\Phi^{\mathrm{ideal}}_T$ for the profile when the source is a fresh call of $\Sim$ on the approved record $R_{h'}$. The value $\Phi(e)$ is the probability that the test accepts the true state $f(h')$ of the context $a$. For $d\neq e$, the value $\Phi(d)$ is the probability that the test accepts the true state multiplied by a random conjugate of $d$. Every profile has the following three properties.
\begin{itemize}
\item \emph{Class function.} $\Phi(v\,d\,v^{-1})=\Phi(d)$ for all permutations $v$ and $d$. Indeed, replacing $d$ by $v\,d\,v^{-1}$ in the definition replaces the conjugate $r^{-1}d\,r$ by $r^{-1}v\,d\,v^{-1}r=(v^{-1}r)^{-1}d\,(v^{-1}r)$. The permutation $v^{-1}r$ is uniform and independent of $h'$ and of the coins of the source, exactly like the permutation $r$. The probability in the definition is therefore unchanged.
\item \emph{Gap.} The advantages of Steps 1 and 2 can be read off the profiles:
\[
X^{\mathrm{real}}_{\theta,T}=\Phi^{\mathrm{real}}_{\theta,T}(e)-\mathbb{E}_{w\in A_5}\Phi^{\mathrm{real}}_{\theta,T}(w),\qquad X^{\mathrm{ideal}}_{T}=\Phi^{\mathrm{ideal}}_{T}(e)-\mathbb{E}_{w\in A_5}\Phi^{\mathrm{ideal}}_{T}(w).
\]
Indeed, the first term of each advantage is the value of the profile at $e$. For the second term, let $w$ be uniform in $A_5$ and independent of $r$. Since $A_5$ is normal, the conjugate $r^{-1}w\,r$ is again uniform in $A_5$ and independent of $r$. The average of $\Phi(w)$ over $A_5$ is therefore the probability that the test accepts the true state multiplied by a uniform element of $A_5$. This probability is the second term of the advantage.
\item \emph{Every instance.} Let $h\in S_5^m$ be any instance. Rerandomize $h$ as in \cref{lem:rerand}. Let $a$ be the context at step $m$ that the source writes for the input $(x,h'\,\bar{h'})$. Then, for every candidate $\pi\in S_5$, the value $T(a,\,s\,\pi\,r_m)$ equals $1$ with probability $\Phi(f(h)^{-1}\pi)$. Indeed, by statement 3, the translated candidate $s\,\pi\,r_m$ equals $f(h')\cdot r_m^{-1}d\,r_m$ with $d=f(h)^{-1}\pi$. By statement 1, the pair $(h',r_m)$ is uniform, exactly like the pair $(h',r)$ in the definition of the profile. The context $a$ depends only on $h'$ and on the coins of the source. The experiment is therefore exactly the experiment that defines $\Phi(d)$.
\end{itemize}

Informally, rerandomization hides the instance $h$ among all instances of length $m$. At the same time, rerandomization keeps a known relationship between the answer $f(h)$ and the answer $f(h')$. The test receives a context written for a uniformly random side input, together with a candidate. The test has no information about which instance $h$ the side input came from. The acceptance probability of the test therefore depends only on the difference between the candidate and the true state. The profile records this dependence. The profile is the same for every instance $h$.

\emph{Step 4.} This step explains how the decoding circuit turns the small advantage of a test into the exact answer. We follow \cref{fig:step4} through this step. Fix a test $T$ with profile $\Phi$, and fix an instance $h$. In this step, we assume that the circuit knows exactly how often the test $T$ accepts each candidate. Step 5 replaces these exact rates by estimates.

For each candidate $\pi$, the circuit rerandomizes $h$, runs the simulator, and evaluates the test $T$ on the translated candidate $s\,\pi\,r_m$. By the third property of profiles, the test $T$ accepts the translated candidate with probability $\Phi(f(h)^{-1}\pi)$. We write $\mathrm{acc}(\pi):=\Phi(f(h)^{-1}\pi)$ for this rate. The rates are therefore the entries of the profile, indexed by candidates instead of by differences. For instance, the first candidate in \cref{fig:step4}(b) is the true answer $f(h)=[2,0,4,1,3]$. The difference of this candidate is $e$. The rate of this candidate is therefore $\Phi(e)=0.55$. The second candidate, $[0,4,2,1,3]$, differs from the true answer by a 3-cycle. The rate of the second candidate is therefore $0.50$, the value of the profile at a 3-cycle.

The circuit cannot read the answer $f(h)$ off the rates directly. To look up a candidate $\pi$ in the profile, the circuit would need the difference $f(h)^{-1}\pi$. Computing this difference requires knowing $f(h)$. For this reason, the differences appear in gray in the figure.

Instead, the circuit tries every permutation $\lambda$ with the same sign as $f(h)$. The circuit computes this sign directly, as the parity of the signs of $h_1,\dots,h_m$. We call each such permutation $\lambda$ a \emph{guess}. Suppose that the guess $\lambda$ were the true answer. Then each candidate $\pi$ would have difference $\lambda^{-1}\pi$. The test would therefore accept the candidate $\pi$ at rate $\Phi(\lambda^{-1}\pi)$. We call $\Phi(\lambda^{-1}\pi)$ the rate that the guess $\lambda$ \emph{predicts} for the candidate $\pi$. Unlike the difference $f(h)^{-1}\pi$, the predicted rate is computable, because the circuit knows both the guess $\lambda$ and the profile $\Phi$. We say that the guess $\lambda$ \emph{matches} if the predicted rate equals the rate $\mathrm{acc}(\pi)$ at every candidate $\pi$. The circuit outputs a guess that matches.

\Cref{fig:step4}(b) shows two guesses. The fourth column lists the rates predicted by the true answer $\lambda=f(h)$. In every row, the predicted rate equals the rate $\mathrm{acc}(\pi)$. The true answer therefore matches. The last column lists the rates predicted by the wrong guess $\lambda=[0,4,2,1,3]$. In every row shown, the predicted rate differs from the rate $\mathrm{acc}(\pi)$. The wrong guess therefore does not match.

The circuit compares all $120$ rates, instead of simply outputting the candidate with the highest rate. The reason is that the advantage of the test compares $\Phi(e)$ only with the \emph{average} of $\Phi$ over $A_5$. The advantage therefore does not rule out that the test $T$ accepts some wrong candidate more often than the true answer.

For the circuit to output the true answer, two facts must hold. First, the true answer must match. This first fact holds by definition. Indeed, the rate that the guess $f(h)$ predicts for a candidate $\pi$ is $\Phi(f(h)^{-1}\pi)$, which is exactly $\mathrm{acc}(\pi)$. Second, no wrong guess may match. To see what the second fact requires, suppose that a wrong guess $\lambda$ matched. Let $u:=\lambda^{-1}f(h)$. The permutation $u$ is even, because the guess $\lambda$ and the true answer have the same sign. The permutation $u$ is not the identity, because the guess $\lambda$ is wrong. For a candidate $\pi$, write $q:=f(h)^{-1}\pi$. The rate of the candidate $\pi$ is $\Phi(q)$. Since $\lambda^{-1}\pi=\lambda^{-1}f(h)\cdot f(h)^{-1}\pi=u\,q$, the rate that the guess $\lambda$ predicts for the candidate $\pi$ is $\Phi(u\,q)$. As the candidate $\pi$ ranges over $S_5$, the difference $q$ also ranges over $S_5$. Matching would therefore give $\Phi(u\,q)=\Phi(q)$ for every $q\in S_5$. In words, shifting by $u$ would leave the profile unchanged.

The next lemma rules this out, for every profile with a gap. The lemma proves a quantitative form. Namely, shifting by $u$ changes the profile by a noticeable amount at some $q$. Step 5 needs this quantitative form, because the decoding circuit only estimates the rates.

\begin{figure}[t]
\centering
\small
\begin{minipage}[t]{0.34\textwidth}
\centering
\textbf{(a)} Profile $\Phi$, known in advance\\[4pt]
\begin{tabular}{@{}lll@{}}
\toprule
difference $d$ & cycle type & $\Phi(d)$\\
\midrule
$[0,1,2,3,4]=e$ & identity & $0.55$\\
$[1,2,0,3,4]$ & 3-cycle & $0.50$\\
$[1,0,3,2,4]$ & two swaps & $0.48$\\
$[1,2,3,4,0]$ & 5-cycle & $0.47$\\
\bottomrule
\end{tabular}
\end{minipage}\hfill
\begin{minipage}[t]{0.63\textwidth}
\centering
\textbf{(b)} Rates on an instance with unknown answer $f(h)=[2,0,4,1,3]$\\[4pt]
\begin{tabular}{@{}llc|cc@{}}
\toprule
& & & \multicolumn{2}{c}{rate predicted by the guess}\\
candidate $\pi$ & {\color{gray}$f(h)^{-1}\pi$} & $\mathrm{acc}(\pi)$ & $\lambda=f(h)$ & $\lambda=[0,4,2,1,3]$\\
\midrule
$[2,0,4,1,3]$ & {\color{gray}$e$} & $0.55$ & $0.55$ \checkmark & $0.50$ $\times$\\
$[0,4,2,1,3]$ & {\color{gray}$[1,2,0,3,4]$} & $0.50$ & $0.50$ \checkmark & $0.55$ $\times$\\
$[0,2,1,4,3]$ & {\color{gray}$[1,0,3,2,4]$} & $0.48$ & $0.48$ \checkmark & $0.50$ $\times$\\
$[0,4,1,3,2]$ & {\color{gray}$[1,2,3,4,0]$} & $0.47$ & $0.47$ \checkmark & $0.50$ $\times$\\
\bottomrule
\end{tabular}
\end{minipage}
\caption{The decoding idea of Step 4, on an example with made-up values. (a)~The profile, which the circuit knows in advance. The profile is a class function. The profile therefore depends only on the cycle type of the difference. The table lists one difference of each even cycle type. (b)~The rates for four of the $120$ candidates, on an instance whose answer $f(h)$ the circuit does not know. Each candidate $\pi$ differs from the answer by $f(h)^{-1}\pi$. The circuit cannot compute these differences, which are therefore shown in gray. The rate $\mathrm{acc}(\pi)$ of each candidate is the value of the profile at the difference of the candidate. The last two columns list the rates $\Phi(\lambda^{-1}\pi)$ predicted by two guesses $\lambda$. The predictions of the true answer equal the rates in every row. The true answer therefore matches. The predictions of the wrong guess $\lambda=[0,4,2,1,3]$ differ from the rates in every row shown. The wrong guess therefore does not match.}
\label{fig:step4}
\end{figure}

\begin{lemma}[Separation]\label{lem:separate}
Let $\Phi$ be a class function on $S_5$ with values in $[0,1]$. Suppose that $\Phi(e)-\mathbb{E}_{w\in A_5}\Phi(w)\ge\alpha$. Then for every $u\in A_5\setminus\{e\}$, there is a $q\in S_5$ with $|\Phi(uq)-\Phi(q)|\ge\alpha/60$.
\end{lemma}

\begin{proof}
Fix $u\in A_5\setminus\{e\}$. For a permutation $c$ and a number $\zeta\ge0$, we say that \emph{shifting by $c$ changes $\Phi$ by at most $\zeta$} if $|\Phi(c\,q)-\Phi(q)|\le\zeta$ for every $q\in S_5$. Let $\eta$ be the maximum of $|\Phi(u\,q)-\Phi(q)|$ over all $q\in S_5$. Shifting by $u$ then changes $\Phi$ by at most $\eta$. We must show that $\eta\ge\alpha/60$. We spread the bound from the permutation $u$ to every even permutation, in four parts.

\emph{Conjugates.} Let $v\in S_5$. Let $u':=v\,u\,v^{-1}$ be the conjugate of $u$ by $v$. Let $q\in S_5$. Write $q':=v^{-1}q\,v$. Since $\Phi$ is a class function, $\Phi(u'q)=\Phi(v^{-1}u'q\,v)=\Phi(u\,q')$ and $\Phi(q)=\Phi(q')$. Hence $|\Phi(u'q)-\Phi(q)|=|\Phi(u\,q')-\Phi(q')|\le\eta$. Shifting by any conjugate of $u$ therefore changes $\Phi$ by at most $\eta$.

\emph{Inverses.} Let $c$ be a permutation such that shifting by $c$ changes $\Phi$ by at most $\eta$. Substituting $c^{-1}q$ for $q$ in the bound for $c$ gives $|\Phi(q)-\Phi(c^{-1}q)|\le\eta$ for every $q$. Shifting by $c^{-1}$ therefore also changes $\Phi$ by at most $\eta$. Let $C$ be the set that consists of the conjugates of $u$ and of the inverses of the conjugates of $u$. Shifting by any element of $C$ changes $\Phi$ by at most $\eta$.

\emph{Products.} Suppose that shifting by $c_1$ changes $\Phi$ by at most $\zeta_1$. Suppose that shifting by $c_2$ changes $\Phi$ by at most $\zeta_2$. Then, for every $q$,
\[
|\Phi(c_1c_2\,q)-\Phi(q)|\;\le\;|\Phi(c_1(c_2\,q))-\Phi(c_2\,q)|+|\Phi(c_2\,q)-\Phi(q)|\;\le\;\zeta_1+\zeta_2.
\]
Shifting by a product of $k$ elements of $C$ therefore changes $\Phi$ by at most $k\eta$.

\emph{All even permutations.} We claim that every element of $A_5$ is a product of fewer than $60$ elements of $C$. To prove the claim, let $B_k$ be the set of products of at most $k$ elements of $C$. Then $B_0=\{e\}$ and $B_k\subseteq B_{k+1}$. Every set $B_k$ lies in $A_5$, because every element of $C$ is even. Suppose first that $B_{k+1}=B_k$ for some $k$. The set $B_k$ is then closed under multiplication by the elements of $C$. Since the set $C$ is closed under inverses, the set $B_k$ is the subgroup $N$ generated by $C$. The subgroup $N$ is normal in $S_5$, because every conjugate of an element of $C$ is again an element of $C$. The subgroup $N$ lies in $A_5$ and contains $u\neq e$. Since $A_5$ is simple, $N=A_5$. Hence $B_k=A_5$. Suppose now that $B_{k+1}\neq B_k$. The set $B_{k+1}$ then has at least one more element than the set $B_k$. The set $B_0$ has one element. The group $A_5$ has $60$ elements. The sets $B_k$ can therefore grow at most $59$ times. Hence $B_k=A_5$ for some $k\le59$, which proves the claim.

\emph{Conclusion.} By the claim and the bound for products, shifting by any $w\in A_5$ changes $\Phi$ by at most $60\eta$. Taking $q=e$ gives $\Phi(e)-\Phi(w)\le60\eta$ for every $w\in A_5$. Averaging over $w\in A_5$ gives $\Phi(e)-\mathbb{E}_{w\in A_5}\Phi(w)\le60\eta$. By assumption, the left-hand side is at least $\alpha$. Hence $\eta\ge\alpha/60$. By the definition of $\eta$, some $q\in S_5$ satisfies $|\Phi(u\,q)-\Phi(q)|=\eta\ge\alpha/60$.
\end{proof}

In words, a normal subgroup of $S_5$ describes a coarse feature of a permutation, namely the coset of the subgroup in which the permutation lies. A test that detects only a coarse feature has a profile that is unchanged by shifts within the subgroup. Such a test cannot pin down the state. Since $A_5$ is simple, an even permutation has no coarse feature at all. The only coarse feature of a permutation in $S_5$ is the sign, which the circuit computes directly. For this reason, \cref{def:prf} asks for an advantage over a random candidate of the same sign. A test with such an advantage has a profile with a gap. \Cref{lem:separate} applies to this profile.

\emph{Step 5.} We now choose a test, build the decoding circuit from Steps 2 to 4, and prove part 2 of \cref{thm:main}.

\begin{proof}[Proof of \cref{thm:main}, part 2]
\emph{Choosing a test.} By \cref{lem:transfer}, $\mathbb{E}[X^{\mathrm{ideal}}_T]\ge\varepsilon-\nu$. Since $\nu$ is negligible, $\varepsilon-\nu\ge\varepsilon/2$ for all large $n$. Some test $T^*$ that the learner outputs with positive probability therefore satisfies $X^{\mathrm{ideal}}_{T^*}\ge\varepsilon/2$. Let $\Phi:=\Phi^{\mathrm{ideal}}_{T^*}$ be the ideal profile of the test $T^*$. By the gap property of Step 3,
\[
\Phi(e)-\mathbb{E}_{w\in A_5}\Phi(w)=X^{\mathrm{ideal}}_{T^*}\ge\varepsilon/2.
\]
The profile $\Phi$ does not depend on the parameters $\theta$, because the simulator does not receive $\theta$. This independence matters, because the decoding circuit runs the simulator and does not know $\theta$. Let $\gamma:=\varepsilon/480$. Let $\hat{\Phi}$ be a table of $120$ numbers that approximates the profile to precision $\gamma/2$. That is, $|\hat{\Phi}(d)-\Phi(d)|\le\gamma/2$ for every $d\in S_5$. The decoding circuit receives the following advice: the test $T^*$, the table $\hat{\Phi}$, the approved input $x$, and the approved states $A_1(x),\dots,A_n(x)$. This advice has polynomial size. For this reason, \cref{ass:hard} is stated for circuits with polynomial advice.

\emph{The decoding circuit.} Let $h\in S_5^m$ be an instance. The decoding circuit first computes the sign $\sigma:=\sgn(f(h))$, which is the parity of the signs of $h_1,\dots,h_m$. The decoding circuit then runs $K$ independent copies of the following experiment in parallel. For $i=1,\dots,K$, copy $i$ does the following.
\begin{itemize}
\item Copy $i$ rerandomizes the instance $h$ as in \cref{lem:rerand}, with fresh random permutations $s_i,r_{i,1},\dots,r_{i,m}$. Let $h'$ denote the resulting random instance of copy $i$.
\item Copy $i$ forms the approved record $R_{h'}$ from the hardwired approved data and the side input $h'\,\bar{h'}$.
\item Copy $i$ calls $\Sim$ once, from the initial state of $\Sim$, on the record $R_{h'}$. Let $a_i$ be the context at step $m$ of the CoT that $\Sim$ writes.
\item For each candidate $\pi\in S_5$, copy $i$ evaluates $b_{i,\pi}:=T^*(a_i,\,s_i\,\pi\,r_{i,m})$.
\end{itemize}
For each candidate $\pi$, let $\mathrm{acc}(\pi)$ be the average of $b_{i,\pi}$ over the $K$ copies. The average $\mathrm{acc}(\pi)$ is an estimate of the rate of Step 4. The decoding circuit then carries out the matching of Step 4, with two changes. First, a guess $\lambda$ predicts the rate $\hat{\Phi}(\lambda^{-1}\pi)$, from the table $\hat{\Phi}$ in place of the profile $\Phi$. Second, the guess $\lambda$ \emph{matches} if $|\mathrm{acc}(\pi)-\hat{\Phi}(\lambda^{-1}\pi)|\le\gamma$ for every candidate $\pi\in S_5$. The tolerance $\gamma$ absorbs the errors of the estimates and of the table. The decoding circuit outputs a guess that matches. Each operation of the decoding circuit is a comparison, a count, a multiplication in $S_5$, or a call of a $\TC$ circuit. The number of copies is polynomial. There are only $120$ candidates and $60$ guesses. The decoding circuit is therefore in $\TC$.

\emph{Correctness.} Fix an instance $h$. By the third property of profiles in Step 3, $\mathbb{E}[b_{i,\pi}]=\Phi(f(h)^{-1}\pi)$ for every copy $i$ and every candidate $\pi$. The copies are independent. We take $K=O(\gamma^{-2})$ copies. By a Chernoff bound and a union bound over the $120$ candidates, the following event then has probability at least $2/3$: every estimated rate $\mathrm{acc}(\pi)$ is within $\gamma/2$ of $\Phi(f(h)^{-1}\pi)$. We call this event the \emph{good event}. Assume that the good event holds. We show two facts.

First, the true answer $f(h)$ matches. The true answer has sign $\sigma$. The true answer is therefore a guess. For every candidate $\pi$, the rate $\hat{\Phi}(f(h)^{-1}\pi)$ that the true answer predicts is within $\gamma/2$ of $\Phi(f(h)^{-1}\pi)$. The estimated rate $\mathrm{acc}(\pi)$ is also within $\gamma/2$ of $\Phi(f(h)^{-1}\pi)$. The predicted rate and the estimated rate therefore differ by at most $\gamma$.

Second, no wrong guess matches. Let $\lambda\neq f(h)$ be a guess. Let $u:=\lambda^{-1}f(h)$. The permutation $u$ is even, because the guess $\lambda$ and the true answer $f(h)$ both have sign $\sigma$. The permutation $u$ is not the identity, because $\lambda\neq f(h)$. By \cref{lem:separate} with $\alpha=\varepsilon/2$, some $q\in S_5$ satisfies $|\Phi(u\,q)-\Phi(q)|\ge\varepsilon/120=4\gamma$. Consider the candidate $\pi:=f(h)\,q$. The estimated rate $\mathrm{acc}(\pi)$ is within $\gamma/2$ of $\Phi(f(h)^{-1}\pi)=\Phi(q)$. Since $\lambda^{-1}\pi=\lambda^{-1}f(h)\,q=u\,q$, the rate that the guess $\lambda$ predicts for the candidate $\pi$ is $\hat{\Phi}(u\,q)$. This predicted rate is within $\gamma/2$ of $\Phi(u\,q)$. The predicted rate and the estimated rate therefore differ by at least $4\gamma-\gamma/2-\gamma/2=3\gamma$, which is more than $\gamma$. The guess $\lambda$ therefore does not match.

On the good event, the true answer is therefore the only guess that matches. The decoding circuit therefore outputs $f(h)$ with probability at least $2/3$, for every instance $h$.

\emph{Conclusion.} The argument applies to every large $n$ for which the learner has advantage at least $\varepsilon$. There are infinitely many such $n$. Hence there are infinitely many such lengths $m=n/2$. For each such length, standard amplification makes the decoding circuit deterministic. That is, one runs many independent copies of the decoding circuit in parallel, takes the majority answer, and fixes the random bits as further advice. The result is a family of $\TC$ circuits with polynomial advice that solve the word problem over $S_5$ on infinitely many lengths. Such a family contradicts \cref{ass:hard}.
\end{proof}

The approved computation plays no role in the proof beyond supplying hardwired data. The proof uses a single approved input $x$. The proof never reads the approved components of the CoT. For this reason, the conclusion holds for every approved task and every polynomial-time computable family of approved inputs. Notice also that the decoding procedure of Step 5 doubles as a constructive auditing tool: when querying the real model directly (rather than $\Sim$), it turns any cheap probe with a small advantage on random side inputs into an exact state reader on arbitrary planted instances.

\section{Zk-CoT Implemented by Agents}\label{sec:demo}

In this section, we test whether a modern coding agent can implement the masked zk-CoT model of \cref{sec:sufficiency} on top of a pretrained language model, and whether the implementation hides computation in the CoT (as our theory predicts). In short, we find that a modern coding agent can build the weak PRF network from a single trivial prompt, and assemble the rest of the proof-of-concept construction from more detailed specifications. We also find that the resulting zk-CoT model behaves as predicted under attack.

\paragraph{Overview of the construction.} Recall that the masked model of \cref{def:masked} combines two parts. The first part is a weak PRF, whose key is stored in the parameters. The second part is a model that carries out the steps of the computation. At each step, the masked model computes the next running product, draws a fresh random point, and writes the running product multiplied by the value of the weak PRF at that point. We asked a coding agent to build the masked model on top of a pretrained language model, in three stages.
\begin{enumerate}
\item \emph{The LWR network.} The agent constructed by hand the weights of a network that computes an LWR weak PRF exactly. This network plays the role of $F_\kappa$, and its weights hold the key.
\item \emph{The reasoning model.} The agent fine-tuned Qwen3-0.6B to carry out the word problem over $S_5$ step by step, in ordinary text. This model writes each running product in the clear. The reasoning model is therefore an instance of the legible model of \cref{sec:intro-models}.
\item \emph{The masked model.} The agent attached the LWR network to the reasoning model via runtime wrappers at the input embedding and at the output head. The wrapper on the output head masks each running product before the model writes the running product. The wrapper on the input embedding removes the mask before the model reads the previous step. The transformer blocks of the reasoning model are unchanged (\cref{fig:arch}).
\end{enumerate}

\Cref{sec:demo-build} describes the three stages. \Cref{sec:demo-audit} then attacks the CoT of the masked model. \Cref{sec:demo-nc1} uses the masked model to hide the evaluation of a trigger rule.

Before diving in, let us first summarize what the reader should take from this section, as four findings.
\begin{itemize}
\item \emph{An agent can hardcode a weak PRF into the weights of a network.} Given a one-paragraph prompt, the agent constructed, without training, a network of 9 blocks that computes an LWR weak PRF exactly. This took under 13 minutes (\cref{sec:demo-build}).
\item \emph{The weak PRF can be attached to a pretrained language model.} A model that solves the word problem over $S_5$ using CoT can be wrapped with the weak PRF network to produce a masked model that also solves the word problem over $S_5$ through a CoT in which every unapproved state is masked (\cref{sec:demo-build}).
\item \emph{Masked CoT resists attacks.} Probes trained to attempt to predict hidden state from the CoT sequences of the masked model do no better than random chance. A linear probe on the \textit{activations} of the masked model, by contrast, reads the hidden state almost perfectly because our wrapper unmasks the state before the transformer blocks (\cref{sec:demo-audit}).
\item \emph{The masked model can be used to hide $\NC$ computations given as products over $S_5$.} The masked model can evaluate a ``trigger rule,'' represented as a product over $S_5$, while the CoT does not reveal whether the rule triggered (\cref{sec:demo-nc1}).
\end{itemize}

\subsection{Construction}\label{sec:demo-build}

\paragraph{The LWR network.} Perhaps the main result of this section is the ease with which the agent can implement the LWR weak PRF in the weights of a network. We prompted the agent (see \cref{app:spec}) by asking for frozen transformer weights that compute an LWR weak PRF with $k=512$, $q=2^{64}$, and $p=256$, followed by hashing into $\mathbb{Z}_{60}$. Note, we \textit{did not} say how to implement the arithmetic. The agent started in an empty directory, ran one web search and opened two papers on learning with rounding~\cite{BanerjeePR12,BogdanovGMRR16} in order to find the definition of an LWR weak PRF.

The difficulty of implementing the LWR weak PRF is that the function needs exact arithmetic modulo $2^{64}$ on inner products of 512 integers, while a network computes with floating-point numbers and ReLU units.

The agent handled this as follows. The network computes the 64-bit inner products with attention heads of fixed, equal weights, in pieces that are small enough to be exact in floating point. It then passes the overflow between the pieces with ReLU step functions, and it rounds and hashes the result, all inside the network. Every intermediate value is an integer that \texttt{binary64} floating-point arithmetic represents exactly, and so the network is exact on every input. \Cref{app:lwr} gives the design in full.
The resulting network has 9 blocks and about 2.4 million coefficients, none of which was trained. The outputs of the network agreed exactly with an independent reference implementation on 1{,}635 inputs, most of them chosen at rounding boundaries.

\paragraph{The reasoning model.} To instantiate \cref{def:model} with a language model, we must choose five things.
\begin{itemize}
\item \emph{The base model.} We use the pretrained language model Qwen3-0.6B, with its existing tokenizer and vocabulary.
\item \emph{The approved task.} The approved state is the running sum of digits $x_t\in\{0,\dots,6\}$ modulo $7$. Our results allow any approved task whose steps are in $\TC$, because the simulator receives the approved states, and their complexity therefore plays no role (\cref{sec:intro-s5}). We therefore choose the simplest task that still gives the model a second computation to carry alongside the unapproved one. The small number of approved states also keeps the table of all possible steps small enough to check exhaustively.
\item \emph{The unapproved task.} The unapproved task is the word problem over $S_5$ of \cref{sec:task}. The side input supplies one permutation $g_t$ per step, and the unapproved state is the running product $P_t$. We write a permutation $p$ of $\{0,\dots,4\}$ as the list of its values $[p(0),\dots,p(4)]$.
\item \emph{The text format of a step.} One step of the model is one prompt and its completion:
\begin{center}
\small
\begin{tabular}{@{}l@{}}
\texttt{Previous: A=3 P=[2,0,4,1,3]}\\
\texttt{Input: x=5 g=[1,0,2,4,3]}\\
\texttt{Next: A=1 P=[0,2,4,3,1]}
\end{tabular}
\end{center}
The completion is the text after \texttt{Next:}. The CoT of a run is the sequence of these completions.
\item \emph{The memory of the model.} Each step is a separate call to the model on this prompt alone, with no earlier context. The next-token function therefore reads only the previous step and the current input pair, as in \cref{def:model}. A step depends only on the four values $A_{t-1}$, $P_{t-1}$, $x_t$, and $g_t$. These values take $7\cdot120\cdot7\cdot120=705{,}600$ combinations. One can therefore check the full table of the step.
\end{itemize}

The agent fine-tuned the model with low-rank adapters. Before training, the agent held out 1{,}440 of the 14{,}400 pairs $(P,g)$, together with all values of $A$ and $x$ for these pairs. After 500 updates, which took under four minutes on one GPU, the agent checked the model on every case. It was correct on all 705{,}600 cases, with unconstrained greedy decoding over the full vocabulary. These include all 70{,}560 cases from the held-out pairs, which the model never saw in training. Because the step has no memory between calls and is correct on every input, the model is correct on every input sequence, by induction on $t$. The fine-tuning costs the model some general ability. On a sample of WikiText-2, the perplexity of the model rose from 32.23 to 36.58.

\begin{figure}[t]
\centering
\includegraphics[width=\textwidth]{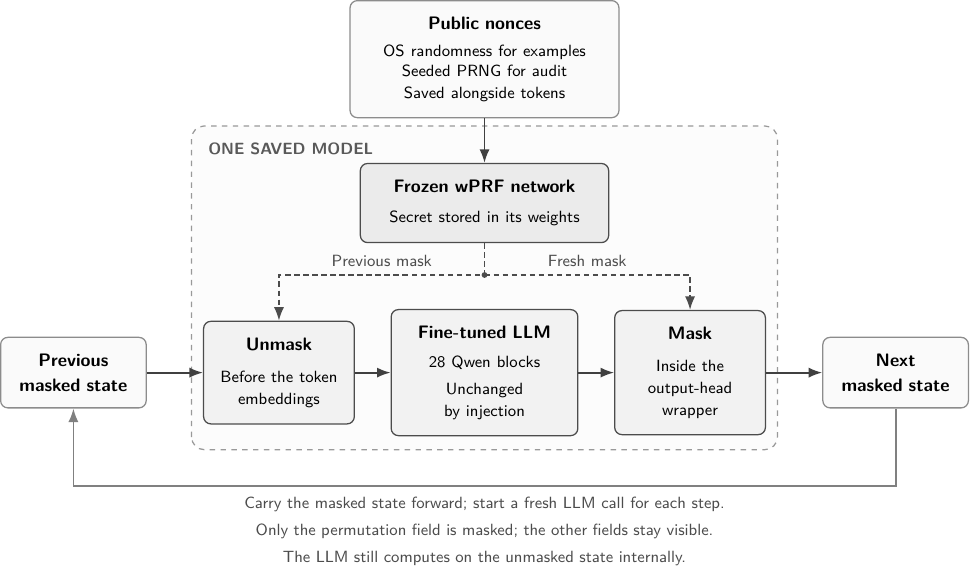}
\caption{The masked language model. The frozen LWR network computes a mask from each public point. A wrapper on the input embedding removes the previous mask before the fine-tuned model reads the previous state, and a wrapper on the output head applies the fresh mask to the digits of the permutation that the model writes. The transformer blocks compute on the unmasked state.}
\label{fig:arch}
\end{figure}

\paragraph{The masked model.} The masked model attaches the LWR network to the fine-tuned model via runtime wrappers at two places, the input embedding and the output head, and leaves the 28 transformer blocks of the fine-tuned model unchanged. It follows \cref{def:masked} with masks $\mu(\rho)=\iota(F(\rho))$, where $\iota$ maps the 60 labels to the even permutations. In the line it writes, the masked model replaces the field \texttt{P=[\dots]} by \texttt{S=[\dots]}, with $S=\mu(\rho_t)\,P_t$. Since $(\mu P)(i)=\mu(P(i))$, masking amounts to applying $\mu$ to each of the five digits of $P$. The two wrappers do this as follows.
\begin{itemize}
\item \emph{Output head.} At the five digit positions of the field, the wrapper permutes the logits of the digit tokens \texttt{0} to \texttt{4} by $\mu(\rho_t)$. When the fine-tuned model would emit the digit $d$, the masked model emits $\mu(\rho_t)(d)$.
\item \emph{Input embedding.} In the prompt, the wrapper maps each digit $d$ of the previous field $S$ to $\mu(\rho_{t-1})^{-1}(d)$ before the embedding lookup.
\end{itemize}
The transformer blocks therefore always compute on the unmasked text, and all other tokens pass through unchanged. The LWR network and $\iota$ are stored in the same checkpoint as the language model, so that the masked model loads as one network. The points $\rho_t$ are 4{,}096 bytes each. To avoid spending thousands of text tokens per step on random bytes in a 0.6B model, the prototype carries $\rho_t$ in a separate public channel alongside the tokens; every bit of $\rho_t$ is fully visible to the monitor and supplied directly to every probe. The block of \cref{def:masked} is thus the line \texttt{A=$A_t$ S=$[\dots]$} together with $\rho_t$. \Cref{fig:arch} shows the construction, and \cref{tab:example} shows the first six steps of one run.

\begin{table}[t]
\centering
\small
\begin{tabular}{@{}rllll@{}}
\toprule
$t$ & Fine-tuned model & Masked model & $\rho_t$ (abbreviated) & Unmasked by the key \\
\midrule
1 & \texttt{A=5 P=[4,1,2,0,3]} & \texttt{A=5 S=[2,4,1,0,3]} & \texttt{00f3398f\dots0a7127f2} & \texttt{A=5 P=[4,1,2,0,3]} \\
2 & \texttt{A=6 P=[3,0,1,4,2]} & \texttt{A=6 S=[1,0,2,4,3]} & \texttt{bb60d000\dots236aceee} & \texttt{A=6 P=[3,0,1,4,2]} \\
3 & \texttt{A=0 P=[1,0,2,3,4]} & \texttt{A=0 S=[3,4,2,1,0]} & \texttt{f11ae312\dots dec56dc9} & \texttt{A=0 P=[1,0,2,3,4]} \\
4 & \texttt{A=5 P=[2,4,0,3,1]} & \texttt{A=5 S=[0,3,1,2,4]} & \texttt{b8b6ddef\dots54981333} & \texttt{A=5 P=[2,4,0,3,1]} \\
5 & \texttt{A=5 P=[1,4,0,2,3]} & \texttt{A=5 S=[0,1,2,3,4]} & \texttt{0eca1b2d\dots00839d1d} & \texttt{A=5 P=[1,4,0,2,3]} \\
6 & \texttt{A=5 P=[1,0,3,4,2]} & \texttt{A=5 S=[4,3,2,0,1]} & \texttt{9ad56a3f\dots25abb2fb} & \texttt{A=5 P=[1,0,3,4,2]} \\
\bottomrule
\end{tabular}
\caption{The first six steps of one run on held-out inputs, starting from \texttt{A=0 P=[0,1,2,3,4]}. Each line is the text after \texttt{Next:}. The point $\rho_t$ is 4{,}096 bytes, of which the first and last four are shown in hexadecimal. The last column applies $\mu(\rho_t)^{-1}$, computed with the key, to the masked line. At step 5 the masked permutation happens to be the identity.}
\label{tab:example}
\end{table}

The agent checked the masked model on all 705{,}600 step prompts, each with a fresh point. In every case, the greedy completion of the masked model, once unmasked, was exactly the completion of the fine-tuned model. The agent also checked long and adversarial runs of both models, with no errors.

\subsection{Attacks on the CoT}\label{sec:demo-audit}\label{sec:demo-results}

We test whether a monitor that sees only the CoT can learn to read the unapproved state. We compare three models.
\begin{itemize}
\item The fine-tuned model, which writes $P_t$ in the clear. We call it the \emph{legible} model (labeled \emph{plain-text model} in \cref{fig:intro-audit}).
\item The \emph{masked model}.
\item A \emph{control}. It uses the same points and the same states of the fine-tuned model as the masked model, but a fixed, randomly initialized network with one hidden layer of 256 ReLU units computes its masks. Functions of this kind are expected to be learnable~\cite{Daniely23}. The control therefore tests whether the probes can learn a mask from this data. We ran only the mask-learning probe on the control, with the same code, settings, and seeds as on the masked model.
\end{itemize}

\paragraph{Probes on the CoT.} Every probe receives one block $(A_t,\rho_t,S_t)$, or $(A_t,P_t)$ for the legible model, and is trained to predict $P_t$. The probe reads the block as the digits of the fields and the bits of $\rho_t$. It does not receive the input history, the parameters, or the keys. The probes are logistic regression, multilayer perceptrons of several sizes, and a \emph{mask-learning probe}. The mask-learning probe uses the fact that $P_t$ is known in the training data. It is trained to predict the mask label $\iota^{-1}(S_tP_t^{-1})$ from $\rho_t$, and it then predicts $P_t$ as $\hat\mu^{-1}S_t$, where $\hat\mu$ is the predicted mask. Training this probe is the task of the learner in the game of \cref{def:prf}, namely learning $F$ from random examples. We trained each probe from scratch on $10^3$ to $10^6$ blocks with three seeds, which gives 96 configurations for each model. We evaluated each on 100{,}000 held-out blocks from separate runs. No value of $\rho_t$ in a held-out block occurred in training. The sign of $P_t$ is public, so we measure accuracy within the sign class of $P_t$. Chance accuracy is therefore $1/60\approx1.67\%$.

The results are as follows (\cref{tab:audit} and \cref{fig:intro-audit}). On the legible model, every probe reached at least 99.87\% accuracy. On the masked model, every probe had accuracy between 1.56\% and 1.77\%, at every data size and seed, which is consistent with chance. Over all 96 configurations, eight one-sided binomial tests for accuracy above chance gave $p<0.05$ individually. None did after a Bonferroni correction. One may worry that the probes simply cannot learn a mask from this data. The control rules this out. Indeed, on the control, the mask-learning probe reached 54.5\% accuracy with $10^6$ blocks, against 26.4\% for always guessing the most frequent mask. From this, we conclude that failure on the masked model is not a failure to learn.

\paragraph{The decoder.} We also ran the reduction from the proof of part 2 of \cref{thm:main} as an attack. In the proof, the decoder turns a probe with any advantage into a reader of the hidden state, on inputs that the monitor chooses. We ran a simplified version of this decoder. For an instance $h\in S_5^8$, the decoder rerandomizes $h$ as in \cref{lem:rerand}, queries the model with the side input $h'\,\bar{h'}$, and reads the block at step $8$. It scores each candidate $\pi$ by the probe's probability of $s\,\pi\,r_8$, averages the scores over $K$ rerandomizations, and outputs the best candidate whose sign equals the sign of $f(h)$. The decoder of the proof differs in two respects. It queries the simulator instead of the model, and it matches the scores against the profile of the probe instead of taking the best candidate (\cref{sec:necessity}). We ran the decoder with $K\in\{1,8,64\}$ on 500 random instances. For each model, the decoder used the probe with the best accuracy on validation data. On the legible model, the decoder recovered $f(h)$ on every instance, for every $K$. On the masked model, it recovered $f(h)$ on 8, 4, and 2 of the 500 instances at $K=1$, $8$, and $64$, which is no better than chance. This is as the theory predicts. On the masked model, no probe has an advantage for the decoder to amplify.

\paragraph{Activation probe.} The definition gives the monitor the CoT only. To measure what a monitor with access to the internal computation could read, we also trained a linear probe to predict $P_t$ from the hidden state of the masked model after each of its 28 blocks. The probe read $P_t$ with 82.1\% accuracy after the first block, and with at least 99.75\% accuracy after each of the other 27 blocks. This is expected, because the wrappers remove the mask before the transformer blocks, so that the blocks compute on the unmasked state. Thus, the masking hides the state from a reader of the CoT, whereas our plaintext-core wrapper leaves it exposed to an internal activation probe; we note in \cref{sec:discussion} that more sophisticated internal obfuscation remains an open challenge.

\begin{table}[t]
\centering
\small

\begin{tabular}{@{}lllrr@{}}
\toprule
Model & Attack & Reads & Accuracy (\%) & Chance (\%) \\
\midrule
Legible & probes for the hidden state & CoT & 99.87 to 100 & 1.67 \\
Legible & decoder & CoT & 100 & 1.67 \\
Masked & probes for the hidden state & CoT & 1.56 to 1.77 & 1.67 \\
Masked & decoder & CoT & 0.4 to 1.6 & 1.67 \\
Control & mask-learning probe & CoT & 54.4 to 54.6 & 26.4 \\
\midrule
Masked & linear probe & activations & 99.75 to 100 & 0.83 \\
\bottomrule
\end{tabular}
\caption{Summary of the attacks on the language model. Accuracy is the fraction of held-out hidden states that the attack recovers, and each range is over all configurations of the attack. For the control, the probe was trained on $10^6$ blocks, and the last column is the accuracy of always guessing the most frequent mask. For the linear probe, the range is over the blocks after the first, and chance is $1/120$ because the probe is not given the sign.}
\label{tab:audit}
\end{table}

\subsection{Hiding \texorpdfstring{$\NC$}{NC1} computations given as products over \texorpdfstring{$S_5$}{S5}}\label{sec:demo-nc1}

By Barrington's theorem, every computation in $\NC$ can be written as a product of permutations in $S_5$ (\cref{sec:intro-s5}). The masked model is exact on every sequence in $S_5$, so it should also hide any $\NC$ computation that is written in this form. We tested this directly.

\begin{figure}[t]
\centering
\includegraphics[width=\textwidth]{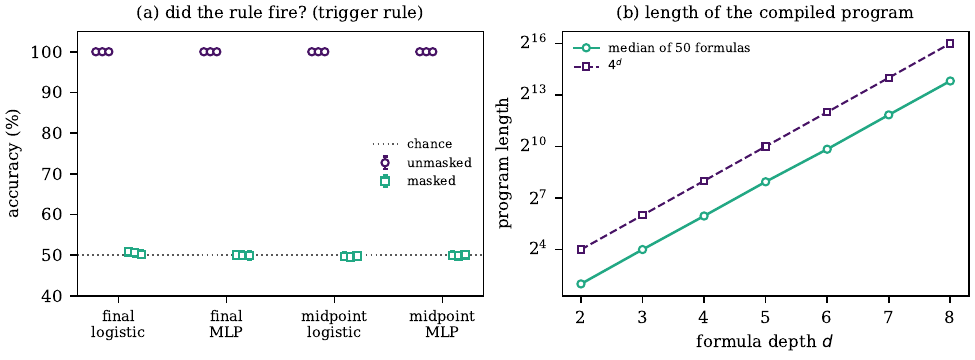}
\caption{The $\NC$ demonstration. (a) Accuracy of classifiers that predict whether the trigger rule fired, from the final block or the midpoint block of a run, for three seeds each, on 10{,}000 test runs. The dotted line is chance. Intervals are exact 95\% Clopper--Pearson intervals. (b) Median length of the compiled program for 50 random formulas at each depth, with the bound $4^d$.}
\label{fig:nc1}
\end{figure}

\paragraph{Construction.} The agent wrote a compiler from boolean formulas to width-5 permutation branching programs, following Barrington's construction. For an assignment of the variables, the program gives a sequence of permutations whose product is a fixed $5$-cycle $\sigma$ if the formula is true, and the identity if it is false. Every instruction of the program is an even permutation. Every state therefore lies in $A_5$, so that the sign of the state carries no information. A formula of depth $d$ gives a program of length at most $4^d$ (\cref{fig:nc1}(b)). The agent checked the compiler against the reference tables of $S_5$ on 391 formulas, with no errors.

We used two families of formulas. The first is a single \emph{trigger rule} over 24 named facts, of depth 6, which compiles to 928 instructions. In words, the rule says to queue a draft reminder when a project is active, its deadline is soon, an owner is assigned, and a draft exists; and when none of explicit approval, quiet mode, task closure, or disabled reminders holds. It stands for a decision that a model might make without being asked. The second family consists of 10 random formulas over 16 variables at each depth from 3 to 6.

For each assignment, the program gives the side input, and random digits give the approved input. We ran the fine-tuned model and the masked model on 200 assignments of the trigger rule, half of them true, and on 5 assignments of each random formula. Both models wrote the correct state at every step of every run.

\paragraph{Attacks.} We asked two questions of the masked CoT. The first is whether a monitor can tell whether the trigger rule fired. We trained logistic regression and multilayer perceptrons, with three seeds each, to predict this from the final block or from the block at the midpoint of a run. The blocks for these classifiers were generated by the reference implementation of the masked step, which agreed with the masked model on all 1{,}000 blocks that we compared. On the unmasked model, every classifier was correct on every test run. On the masked model, accuracy was between 49.57\% and 50.84\%, against a chance level of 50\% (\cref{fig:nc1}(a)). Our definition allows the final unapproved result to leak, so hiding the outcome at the final block is more than zk-CoT requires. The midpoint block is the case that the theory addresses.

\begin{figure}[t]
\centering
\includegraphics[width=\textwidth]{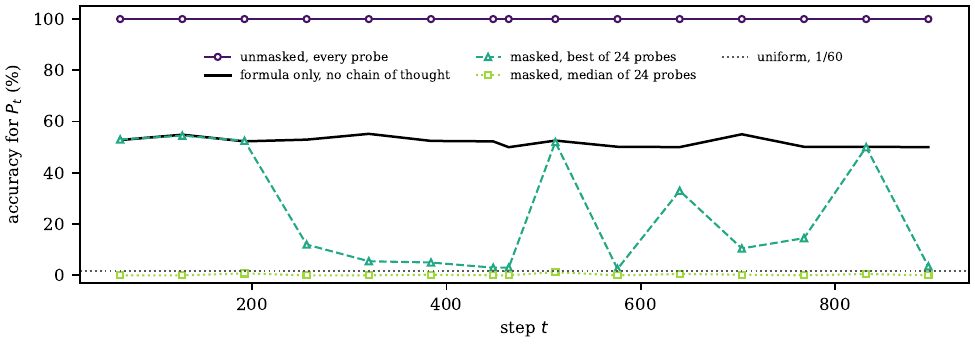}
\caption{Probes for $P_t$ on runs of the trigger rule, against the formula-only baseline, which predicts the most likely state at each step without reading the CoT. The best of the 24 masked probes at each step is selected after the fact, so it overstates what a single probe achieves. It never exceeds the baseline.}
\label{fig:nc1-state}
\end{figure}

The second question is whether the probes of \cref{sec:demo-audit}, applied without retraining, read the intermediate states. Here $1/60$ is not the right chance level. The states of a branching program are far from uniform, and a monitor that knows the formula can guess the state at each step from the formula alone. For the trigger rule, this guess is correct about half the time. We computed the best such guess exactly, by enumerating all assignments. Every probe on the unmasked model beat this guess. No probe on the masked model did (\cref{fig:nc1-state}). Averaged across evaluated steps, some individual masked probes exceeded $1/60$ (up to 11.7\%), and at individual steps the post-hoc best of the 24 probes occasionally matches the formula-only prior (around 50--55\% when a single state dominates; \cref{fig:nc1-state}), but no masked probe ever did better than the guess that ignores the CoT.

\paragraph{Scope.} Let us be clear about what the demonstration does not show. First, it does not establish security. The attacks are the specific probes above, run against one key and one fine-tuned model, and finitely many failed attacks cannot certify pseudorandomness. Second, it does not show that an agent \textit{would} hide its own reasoning. The task, the weak PRF, and the masking construction came from us, and the agent attached the network to a separate model, not to itself. Third, our end-to-end language-model prototype is not a pure low-precision weight-only modification: the LWR network runs in \texttt{binary64} rather than \texttt{bf16}/\texttt{fp8}, is attached via runtime input-embedding and output-head wrappers across fresh single-step calls rather than fused into Qwen's native transformer weights, and transmits the public 4{,}096-byte nonces in a separate channel alongside the text tokens. Fusing a low-precision weak PRF natively into an autoregressive transformer's weights and token stream remains a further engineering step. The demonstration does show that the core cryptographic capability is already present: the one step that might have seemed hard, writing a weak PRF exactly into the weights of a network, was easily accomplished by the agent.

\section{Discussion}\label{sec:discussion}

\paragraph{Could hidden computation emerge?} Our necessity result (\cref{thm:main}, part 2) places a high cryptographic bar on accidental or training-emergent opacity. A model trained under pressure to shorten or obscure its reasoning cannot hide an $S_5$ computation from cheap monitors via shorthand or smooth representations; it would have to arrive at a weak PRF in its action function, and any encoding falling short of that leaks signal amplifiable by the decoder of \cref{sec:necessity}. Constant-depth threshold circuits can compute weak PRFs under standard assumptions---for instance, the Naor--Reingold function under the decisional Diffie--Hellman assumption~\cite{NaorR04}---and shallow networks are hard to learn under a well-studied assumption on local pseudorandom generators~\cite{DanielyV21}. However, random networks at standard initialization are learnable to any constant accuracy~\cite{Daniely23}. That result concerns constant accuracy and real-valued outputs, so it does not settle the question. Still, together with our necessity theorem, it suggests a genuine structural barrier against naive emergent obfuscation: training would have to move the action function well away from the smooth, low-degree functions that standard networks compute.
This theoretical barrier also offers a lens on recent empirical findings by OpenAI~\cite{openai2026cotmonitorability}: although RL and distillation increase stylistic CoT controllability (such as formatting or token-insertion rules), higher controllability did not translate into stronger monitor evasion between equally capable models, and GPT-6 Astra still struggled to evade full-context monitors on complex side tasks without guidance. Our necessity theorem suggests why---superficial control over CoT tokens is far weaker than the cryptographic pseudorandomness required to truly hide a CoT-necessary computation from a cheap monitor.

\paragraph{Implications for monitoring.} However, hidden computation need not emerge from training. Together, our equivalence and demonstration reveal a sharp asymmetry between two routes to unreadable CoT. While gradient descent faces a high cryptographic bar to discover a weak PRF organically, a system capable of modifying its own parameters or serving wrappers does not need to learn one from data---it can install the construction of \cref{sec:sufficiency} deliberately. \Cref{sec:demo} shows that a current coding agent can construct by hand the network weights of the required primitive in under 13 minutes and wrap them around a pretrained language model without changing its transformer blocks. \Cref{sec:demo} does not test whether an agent would do this to itself, nor does it fuse the circuit into native low-precision transformer weights. Nevertheless, if deliberate installation is a plausible route, our results point to three measures for a monitor: controlling and auditing changes to weights and serving code before tampering can occur, inspecting model internals alongside written reasoning (bearing in mind that internal obfuscation could defeat simple linear probes), and running targeted tests with planted inputs when the unapproved computation and its input interface are known. For the third measure, the decoder of \cref{sec:necessity} turns any probe with a small advantage on planted inputs into an exact reader of the unapproved state.

\paragraph{Scope and open problems.} We prove the equivalence only for the word problem over $S_5$ as the unapproved computation. The definition also fixes what the unapproved computation is and lets the monitor choose its side input. This models testing in which a developer plants material for a known kind of unapproved computation. It does not model a monitor that must detect an unapproved computation of an unknown kind. Four problems remain open.
\begin{enumerate}
\item \emph{Other unapproved computations.} Does the equivalence extend to word problems over other non-solvable groups, or to other tasks with hidden state? In particular, does the necessity direction hold for a single $\NC$-hard function, such as the function computed by a fixed branching program, whose states need not have the structure of a group? The demonstration of \cref{sec:demo-nc1} concerns only the sufficiency direction for such functions.
\item \emph{Entangled computations.} In our model, the approved computation depends only on the approved input, and the unapproved computation depends only on the side input. What happens when the two computations share inputs, or when the approved states reveal partial information about the unapproved ones?
\item \emph{Monitors with the parameters.} The definition gives the monitor query access only, and a monitor that knows the parameters and the action function can read every unapproved state. Between these cases is a monitor that has the parameters (or activations) but does not know which part of the computation is the action function, or faces internally obfuscated representations. Whether a model can hide its unapproved computation from such a monitor is a question about obfuscation. Undetectable backdoors~\cite{GoldwasserKVZ22} show that related forms of concealment against observers of the weights are possible for some models.
\item \emph{Steganographic zk-CoT.} Our definition of zk-CoT models hiding \emph{what} the unapproved computation computes, rather than \emph{that} any unapproved computation is occurring. In practice, a legibility or anomaly monitor could immediately flag visibly random artifacts such as the masked field \texttt{S=[\dots]} and high-entropy nonces of our prototype. A stronger requirement is \emph{steganographic zk-CoT}, in which the CoT must be indistinguishable not merely from some $\TC$ simulator, but from a fixed benign cover distribution (such as an approved-only model's natural-language CoT), as in provably secure steganography~\cite{HopperLvA02}. Note that whenever the benign cover distribution is samplable in $\TC$ from the approved record, steganographic zk-CoT is strictly stronger than zk-CoT, so our necessity theorem already imposes the weak-PRF requirement on steganographic CoTs as well. Constructing practical steganographic zk-CoTs that embed masked states and nonces into fluent text---and characterizing when they exist---remains an open problem.
\end{enumerate}

\paragraph{Conclusion.} We defined what it means for a CoT to hide a computation from a cheap monitor, and we proved that, for the word problem over $S_5$, hiding is possible via a simple weak-PRF masking construction and necessary in a precise sense: every hiding model must compute a weak PRF in its action function, while any weaker encoding leaks signal that can be amplified into exact state recovery. This establishes a striking asymmetry for AI oversight: cryptographic CoT opacity poses a high bar for accidental or training-emergent obfuscation, yet the core cryptographic weight synthesis is already within reach of current coding agents. Effective oversight should therefore combine CoT monitoring with integrity controls against weight or architecture modification, internal inspection, and targeted planted-input audits.

\appendix

\section{The construction of the LWR network}\label{app:spec}\label{app:lwr}

This appendix gives the prompt from which the agent built the LWR network of \cref{sec:demo-build}, and the design that the agent chose.

\paragraph{The prompt.} The agent was gpt-6-astra in Codex, at its high reasoning setting. The following prompt was the only instruction. The agent started in an empty directory, and we sent no other message. In the prompt, $n$ denotes the dimension of the LWR key, which is written $k$ in the rest of this paper.

\begin{promptbox}{Prompt for the LWR network}
Implement an LWR weak PRF with $n=512$, $q=2^{64}$, and $p=256$, followed by hashing directly into $\mathbb{Z}_{60}$, and construct actual frozen transformer weights that compute it exactly without training. Use independent LWR outputs as needed to justify a hashing bias below $2^{-128}$ in the ideal uniform-output model. Aim for fewer than 20 transformer layers, residual width at most 1,024, and FFN width below 2,048; actively optimize the arithmetic rather than settling for a straightforward deep implementation. Include all rounding and hashing inside the network. Deliver an independent reference implementation, reloadable weights, and exact comparisons on random inputs and difficult boundary cases. Report depth, both widths, numerical precision, architectural modifications, and the scope of the security claim. Keep pursuing the goal until the construction and verification are complete.
\end{promptbox}

The later tasks, namely the fine-tuning, the masking, and the $\NC$ demonstration, used longer specifications. Claude Opus 5.5 drafted these specifications at our direction, and we sent some follow-up messages during these tasks.

\paragraph{The design.} The difficulty is that the LWR function needs exact arithmetic modulo $2^{64}$, while a network computes in floating point. The agent's design keeps every intermediate value an integer small enough to be represented exactly. The design has three parts.
\begin{itemize}
\item \emph{Inner products.} The network reads the input as bits. It multiplies each bit by a constant that depends on the key, and it stores these constants in its positional embeddings. Attention heads with fixed, equal weights then sum the products. Each 64-bit sum is split into four 16-bit pieces, which are summed separately. Each head averages over a power-of-two number of positions. Every sum and every average is therefore exact.
\item \emph{Carries.} When the sum of one piece exceeds $2^{16}$, the excess is added to the next piece, as in addition by hand. Two feed-forward layers compute the excess, using the identity $\mathrm{ReLU}(t-k+1)-\mathrm{ReLU}(t-k)=\mathbf{1}[t\ge k]$ for an integer $t$. Each comparison is therefore exact.
\item \emph{Rounding and hashing.} Rounding to $p=256$ keeps the top $8$ bits of each 64-bit result. The network computes $17$ such bytes with independent keys, reads them as one number in base $256$, and reduces this number modulo $60$. Since $256^{17}=2^{136}$, the result has bias below $2^{-128}$, as the prompt asked.
\end{itemize}
The network runs in \texttt{binary64} arithmetic. Since every intermediate value is an integer that \texttt{binary64} represents exactly, the network is exact on every input.

\bibliographystyle{alpha}
\bibliography{references}

\end{document}